\pdfoutput=1
\documentclass[a4paper,UKenglish,cleveref,autoref,thm-restate]{lipics-v2021}%
\nolinenumbers
\newenvironment{proofof}[1]{\begin{proof}\ignorespaces}{\end{proof}}
\newcommand{\expheading}{\subsection}
\usepackage{booktabs,tikz}
\usepackage[ruled,vlined,linesnumbered]{algorithm2e}
\usepackage{float}%
\SetKwInput{KwIn}{Input}\SetKwInput{KwOut}{Output}

\newcommand{\R}{\mathbb{R}}
\newcommand{\GGD}{\mathrm{GGD}}
\newcommand{\Cost}{\mathrm{Cost}}
\newcommand{\RGGDdelta}{\mathrm{RGGD}_{\Delta}}
\newcommand{\RGGD}{\mathrm{RGGD}}
\newcommand{\GGDA}{\GGD_{\mathrm{A}}}
\newcommand{\LB}{\mathrm{LB}}
\newcommand{\G}{\mathcal{G}}
\newcommand{\vol}{\mathrm{Vol}}
\newcommand{\Gc}{\G_{\Delta,s,L}(\R^d)}
\newcommand{\len}[1]{{\lvert\overline{#1}\rvert}}
\newcommand{\eqdef}{\stackrel{\text{def}}{=}}
\newcommand{\codeurl}{\url{https://github.com/sushovan4/ggd-approx}}
  \newcommand{\appref}[1]{\cref{#1}}

\title{Approximating the Geometric Graph Distance: A Metric Relaxation, an Approximation Scheme, and Hardness}
\titlerunning{Approximating the geometric graph distance}
\author{Vitaliy Kurlin}{Department of Computer Science, University of Liverpool, United Kingdom}{vitaliy.kurlin@gmail.com}{}{}
\author{Sushovan Majhi}{Data Science Program, George Washington University, Washington, DC, USA}{s.majhi@email.gwu.edu}{}{}
\author{Carola Wenk}{Department of Computer Science, Tulane University, New Orleans, LA, USA}{cwenk@tulane.edu}{}{}
\authorrunning{V. Kurlin, S. Majhi, and C. Wenk}
\Copyright{Vitaliy Kurlin, Sushovan Majhi, and Carola Wenk}
\ccsdesc[500]{Theory of computation~Computational geometry}
\ccsdesc[300]{Theory of computation~Approximation algorithms analysis}
\keywords{geometric graphs, graph distance, metric relaxation, approximation algorithms, molecular graphs}
\category{}
\relatedversion{}
\supplement{Code: \codeurl}\funding{}
\acknowledgements{}
\hideLIPIcs

\begin{document}
\maketitle

\begin{abstract}
The geometric graph distance (GGD) compares graphs embedded in a Euclidean space---molecules, road networks, line drawings---by matching their vertices and charging vertex displacements and changes of edge length.
It is a metric on graphs without isolated vertices, and it is $\mathcal{NP}$-hard to compute.
We show how its approximability depends on the ratio $L/s$ of the longest edge to the smallest vertex separation.
Letting every edge choose its partner relaxes the matching, and making these choices injective gives a metric computable in polynomial time.
For graphs of maximum degree $\Delta$, with vertex and edge weights $C_V$ and $C_E$, this metric is within a factor $O(\Delta(1+C_E/C_V)L/s)$ of the GGD, and at fixed $C_E/C_V$ the linear dependence on $L/s$ is necessary.
The proof also gives an approximation within this factor for every $L/s$, in $O(\Delta n\log n)$ time for $n$ vertices in fixed dimension.
For bounded $\Delta$, $L/s$ and $C_E/C_V$, in fixed dimension, the GGD admits an efficient polynomial-time approximation scheme (EPTAS); yet already for $L/s=2$ and $C_V\le2\sqrt2C_E$ the GGD is $\mathcal{NP}$-hard, with integer coordinates of polynomial size, and has no fully polynomial scheme unless $\mathcal{P}=\mathcal{NP}$.
When $L/s$ may grow polynomially in $n$, the GGD is $\mathcal{APX}$-hard, so that it admits no polynomial-time approximation scheme unless $\mathcal{P}=\mathcal{NP}$; all our hardness holds for plane graphs that are disjoint unions of paths.
For $L/s$ small compared with the ratio of the vertex and edge weights, a minimum cut computes it exactly.
In experiments on molecules and letter drawings, the median ratio of the exact distance to the relaxation is $1.1$ to $1.7$, and $1.6$ to $2.3$ for its metric form, which on four published benchmarks is within five points of the best of six other distances.
\end{abstract}

\section{Introduction}\label{sec:intro}
A \emph{geometric graph} is a graph embedded in $\R^d$: a molecule, a road network, a line drawing.

A natural distance between geometric graphs is the \emph{geometric graph distance} (GGD), introduced in \cite{Cheong2009} and studied in \cite{MajhiWenk2024}.
It matches the vertices of one graph partially and injectively to the vertices of the other, and charges the Euclidean displacement of every matched vertex, the change in length of every matched edge, and the full length of every unmatched edge.
The GGD is a metric of edit type: an optimal matching says which vertices and edges of the two graphs correspond and which are missing or extra, and, up to a constant factor, its cost is that of editing one graph into the other \cite[Prop.~18]{MajhiWenk2024}, while the bottleneck distances between graphs collected in \cite{Buchin2023} report the largest local deviation.
But its computation is $\mathcal{NP}$-hard \cite{Cheong2009}, even for planar graphs \cite[Prop.~21]{MajhiWenk2024}.
The reduction is instructive: its graphs are disjoint unions of paths, and what makes it work is that the edges are long compared with the distances between vertices, so that the ratio $L/s$ of the longest edge to the smallest vertex separation grows with the instance.
Two basic questions have remained open: how well the GGD can be approximated, and whether it is equivalent, up to a constant factor, to a distance that can be computed in polynomial time, in the spirit of the question of \cite{Buchin2023} on the equivalence of the known distances between graphs.
We show that $L/s$ also shapes approximability: constant $L/s$ admits an approximation scheme, polynomially growing $L/s$ excludes one, and a bounded ratio does not make the problem easy; a constant factor for unbounded $L/s$ is open. Bounded $L/s$ is natural for molecules, with physical bond lengths: on QM9, $\Delta\le4$ and $L/s\le1.82$ (\appref{app:exp}).

\subsection{Related work}
The Graph Mover's Distance of \cite{Majhi2023GMD} replaces the GGD by an earth mover's distance between vertices that carry their positions and the lengths of their incident edges; it is computable in $O(n^3)$ time, but it is only a pseudo-metric, and needs the edges at each vertex to be ordered.
The survey \cite{Buchin2023} collects the metric properties of Hausdorff, Fr\'echet, path-based, traversal, and edit distances between immersed and embedded graphs and leaves open whether any two of them are equivalent up to constant factors; the graph distances of \cite{Akitaya2021} among them are $\mathcal{NP}$-hard; \cite{Chambers2026} compares several of them, with graph sampling \cite{Aguilar2024} and topological transforms, by nearest-neighbour classification on small geometric graphs.
Already the edit distance of unlabelled graphs under insertions and deletions of edges admits no PTAS unless $\mathcal{P}=\mathcal{NP}$ \cite{Lin1994}.
For attributed graphs, the bipartite assignment of \cite{RiesenBunke2009}, the star matching of \cite{Zeng2009} and the Hausdorff matching of \cite{Fischer2015} bound the edit distance from above and below in polynomial time, without approximation guarantees; the branch lower bounds of \cite{BlumenthalGamper2018} compare vertices with their incident edges by one assignment, close in spirit to our relaxations of edges, and binary linear programs compute it exactly \cite{JusticeHero2006,Lerouge2017}.
The GGD is itself the least cost of an edit path of the kind induced by a partial injective vertex map \cite[Prop.~1]{Bougleux2017}, but with edge labels determined by the vertex labels, a geometry our results rest on.

\subsection{Our contribution}
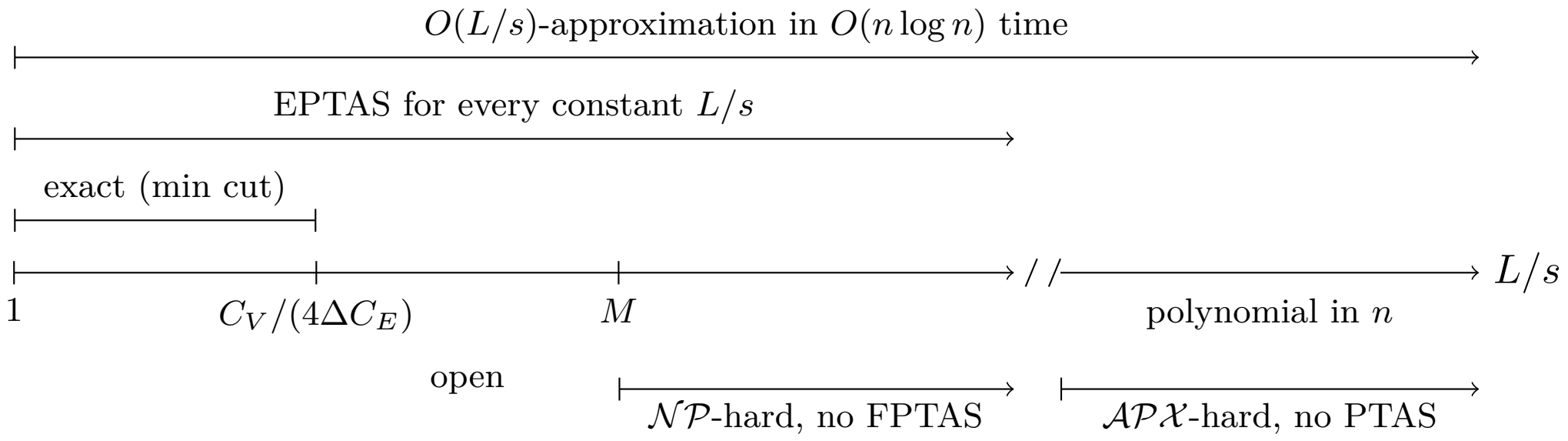
\begin{figure}[H]
\centering
\begin{tikzpicture}[x=1cm,y=1cm]
  \draw[->] (0,0) -- (8.6,0); \draw[->] (9.0,0) -- (12.6,0) node[right] {$L/s$};
  \draw (8.7,-0.12) -- (8.8,0.12) (8.9,-0.12) -- (9.0,0.12);
  \draw (0,0.1) -- (0,-0.1) node[below] {\footnotesize $1$};
  \draw (2.6,0.1) -- (2.6,-0.1) node[below] {\footnotesize $C_V/(4\Delta C_E)$};
  \draw (5.2,0.1) -- (5.2,-0.1) node[below] {\footnotesize $M$};
  \node[below] at (10.8,-0.1) {\footnotesize polynomial in $n$};
  \draw[|-|] (0,0.45) -- node[above] {\footnotesize exact (min cut)} (2.6,0.45);
  \draw[|->] (0,1.15) -- node[above] {\footnotesize EPTAS for every constant $L/s$} (8.6,1.15);
  \draw[|->] (0,1.85) -- node[above] {\footnotesize $O(L/s)$-approximation in $O(n\log n)$ time} (12.6,1.85);
  \node at (3.9,-0.95) {\footnotesize open};
  \draw[|->] (5.2,-1.0) -- node[below] {\footnotesize $\mathcal{NP}$-hard, no FPTAS} (8.6,-1.0);
  \draw[|->] (9.0,-1.0) -- node[below] {\footnotesize $\mathcal{APX}$-hard, no PTAS} (12.6,-1.0);
\end{tikzpicture}
\caption{The regimes of $L/s\ge1$ for fixed $d$, $\Delta$, $C_V$ and $C_E$ (the exact regime is empty unless $C_V>4\Delta C_E$), with $M=\max\{2,\lceil C_V/(\sqrt2C_E)\rceil\}$; the hardness holds already for $\Delta=2$ in the plane (not $d=1$ or $\Delta=1$), and between constant and polynomial $L/s$ the complexity is open.}
\label{fig:regimes}
\end{figure}

Let $\Gc$ denote the class of geometric graphs in $\R^d$ of maximum degree $\Delta$, with edges of length at most $L$ and vertices pairwise at least $s$ apart.
\begin{enumerate}
\item \emph{A metric relaxation} (Sections~\ref{sec:lb} and~\ref{sec:constant}).
Letting every edge choose its partner independently gives a lower bound on the GGD, and requiring these choices to be injective gives a metric computable by one assignment problem.
On $\Gc$ both are within a factor linear in $L/s$ of the GGD (Theorem~\ref{thm:A} and Corollary~\ref{cor:rggdD}), so on $\Gc$ the GGD is equivalent to a metric computable in polynomial time, and a simple matching approximates it within that factor for every $L/s$ (Corollary~\ref{cor:approx}).
\item \emph{Approximation and hardness} (Sections~\ref{sec:ptas} and~\ref{sec:hard}).
On $\Gc$, in fixed dimension, the GGD admits an efficient PTAS (Theorem~\ref{thm:B}; Figure~\ref{fig:regimes}).
When $L/s$ may grow polynomially in the number $n$ of vertices, already as $n^c$ for any fixed $c>0$, it is $\mathcal{APX}$-hard (Theorem~\ref{thm:noptas}), so there is no PTAS unless $\mathcal{P}=\mathcal{NP}$.
At every constant $L/s\ge M$, with $M$ depending on $C_V/C_E$ only, it is still $\mathcal{NP}$-hard, with polynomially bounded values (Theorem~\ref{thm:npbounded}), and there is no FPTAS unless $\mathcal{P}=\mathcal{NP}$ and, within the usual hierarchy of schemes, an EPTAS is best possible there, while for $L/s<C_V/(4\Delta C_E)$ a minimum cut solves it exactly (Proposition~\ref{prop:mincut}); the regimes in between are open, and so are the growth rates of $L/s$ between those where the scheme is polynomial and $n^{\Omega(1)}$ (Section~\ref{sec:open}).
\item \emph{Experiments} (Section~\ref{sec:exp}).
On molecules and letter drawings the median ratio of the exact GGD to the relaxation is $1.1$ to $1.7$, and $1.6$ to $2.3$ for the metric, which on four published benchmarks is comparable to six other distances.
\end{enumerate}

\emph{Techniques.}
For the PTAS (Section~\ref{sec:ptas}), edges of small relaxed cost force the images of their endpoints, so a matching can be fixed on the boundaries of a shifted grid at small cost, and locality lets the columns be solved exactly by a sweep.
For $\mathcal{APX}$-hardness (Section~\ref{sec:noptas}), zigzag drawings reduce common integer partition to the GGD, and an encoding of bounded $3$-dimensional matching with polynomially large integers yields a PTAS-reduction.
For $\mathcal{NP}$-hardness (Section~\ref{sec:hardbounded}), two parallel copies of a path give a wire two cheap states, shared vertices of $H$ make wires conflict, and planar independent set is routed through wires.

\section{The geometric graph distance}\label{sec:prelim}
We follow the notation of \cite{MajhiWenk2024}.
A (finite) combinatorial graph $G=(V^G,E^G)$ is a \emph{geometric graph} of $\R^d$ if $V^G\subset\R^d$ and the straight-line segments $\{\overline{ab}\mid(a,b)\in E^G\}$ intersect (possibly) at their endpoints.
The set of geometric graphs of $\R^d$ is denoted by $\G(\R^d)$, and its subset of graphs without isolated vertices by $\G_0(\R^d)$.
We identify an edge $e=(u,v)\in E^G$ with the segment $\overline{uv}$, and write $|e|=\len{uv}$ for its length, $\vol(G)\eqdef\sum_{e\in E^G}|e|$, and $\deg(u)$ for degrees; $n\eqdef|V^G|+|V^H|$ and $m\eqdef|E^G|+|E^H|$. Running times count operations on a real RAM with square roots and floor, unless a Turing machine is named.

\begin{definition}[Inexact matching \cite{MajhiWenk2024}]\label{def:pi}
Let $G,H\in\G(\R^d)$, and let $\epsilon_V$ and $\epsilon_E$ be a \emph{dummy vertex} and a \emph{dummy edge}.
An (inexact) \emph{vertex matching}, or simply a \emph{matching}, of $G$ to $H$ is a map $\pi\colon V^G\to V^H\cup\{\epsilon_V\}$ that is injective on the vertices it does not send to $\epsilon_V$.
The set of vertex matchings is denoted by $\Pi_V(G,H)$.
For $e=(u_1,u_2)\in E^G$ we put $\pi(e)\eqdef(\pi(u_1),\pi(u_2))$ if this is an edge of $H$, and $\pi(e)\eqdef\epsilon_E$ otherwise.
\end{definition}
A matching pays for displacements, length changes and unmatched edges.
\begin{definition}[Geometric graph distance \cite{MajhiWenk2024}]\label{def:ggd}
For positive constants $C_V,C_E$ and $\pi\in\Pi_V(G,H)$,
\begin{multline*}
\Cost(\pi)\eqdef\sum_{\substack{u\in V^G\\ \pi(u)\neq\epsilon_V}}C_V|u-\pi(u)|
+\sum_{\substack{e\in E^G\\ \pi(e)\neq\epsilon_E}}C_E\bigl|\,|e|-|\pi(e)|\,\bigr|\\
+\sum_{\substack{e\in E^G\\ \pi(e)=\epsilon_E}}C_E|e|
+\sum_{f\in E^H\setminus\pi(E^G)}C_E|f|,
\end{multline*}
and $\GGD(G,H)\eqdef\min_{\pi\in\Pi_V(G,H)}\Cost(\pi)$.
\end{definition}
We say that $u$ is \emph{matched} if $\pi(u)\neq\epsilon_V$, that $e\in E^G$ is matched if $\pi(e)\neq\epsilon_E$, and that $f\in E^H$ is matched if $f=\pi(e)$ for some $e\in E^G$.
We use the convention $|u-\epsilon_V|=0$, so that sums and bounds of vertex displacements may run over all vertices.
$\GGD$ is a metric on $\G_0(\R^d)$, and deciding whether $\GGD(G,H)\le\tau$ is $\mathcal{NP}$-hard even for planar graphs and arbitrary $C_V,C_E$ \cite{MajhiWenk2024}.
The \emph{geometric edit distance} $\mathrm{GED}$ of \cite{MajhiWenk2024}, the minimum cost of a sequence of vertex and edge insertions, deletions and translations turning $G$ into $H$, satisfies $\GGD\le\mathrm{GED}\le(1+\Delta C_E/C_V)\GGD$ on graphs of maximum degree $\Delta$ \cite[Prop.~18]{MajhiWenk2024}.

The vertex term of the GGD makes optimal matchings local: matching a vertex far from itself costs more than leaving it, and its edges, unmatched.
\begin{lemma}[locality]\label{lem:local}
Let the maximum degree of $G$ be at most $\Delta$ and its edge lengths at most $L$.
Every optimal matching $\pi$ satisfies
\[
|u-\pi(u)|\le r\eqdef\frac{2\Delta C_EL}{C_V}\qquad\text{for all $u\in V^G$.}
\]
If moreover the vertices of $H$ are pairwise at least $s$ apart, then in an optimal matching each $u\in V^G$ is either unmatched or matched to one of at most $Q=(1+2r/s)^d$ vertices of $H$, namely those in the closed ball $B(u)$ of radius $r$ about $u$.
\end{lemma}
\begin{proof}
Suppose $|u-\pi(u)|>r$, and let $\pi'$ be the matching that agrees with $\pi$ except that $u$ and $\pi(u)$ are left unmatched.
The vertex term $C_V|u-\pi(u)|>2\Delta C_EL$ of $\pi$ is absent from $\pi'$.
Each of the at most $\Delta$ edges $e$ at $u$ that $\pi$ matches, to $f$ say, is unmatched by $\pi'$, and so is $f$: its cost changes from $C_E||e|-|f||$ to $C_E(|e|+|f|)$, an increase of $2C_E\min\{|e|,|f|\}\le2C_EL$.
No other term changes, since the only edges of $H$ at $\pi(u)$ whose status changes are these $f$.
Hence $\Cost(\pi')<\Cost(\pi)$, contradicting optimality.
The bound $Q$ follows by packing: the balls of radius $s/2$ about the vertices of $H$ in $B(u)$ are disjoint and lie in the ball of radius $r+s/2$ about $u$.
\end{proof}

For $\Delta\in\mathbb{N}$ and $0<s\le L$ we denote by $\Gc$ the set of $G\in\G_0(\R^d)$ with maximum degree at most $\Delta$, all edge lengths at most $L$, and $|u-u'|\ge s$ for all distinct $u,u'\in V^G$.
On $\Gc$, every vertex has, in an optimal matching, at most $Q$ candidate partners, a number that depends only on $d$, $\Delta$, $L/s$ and $C_E/C_V$.
Every edge of a graph in $\Gc$ has length at least $s$, and, by the same packing argument, a ball of radius $x$ contains at most $(1+2x/s)^d$ of its vertices; so degrees are below $(1+2L/s)^d$; $\Delta$ only sharpens constants.

\section{The relaxed geometric graph distance}\label{sec:lb}\label{app:lb}We relax a matching by not matching vertices at all: every edge chooses its partner independently, and the displacement of a vertex is shared among its edges.

\subsection{The relaxed distance}
An edge matching assigns every edge its own partner.
\begin{definition}[Edge matching]\label{def:assign}
Let $G,H\in\G(\R^d)$.
An \emph{edge matching} of $G$ to $H$ is a map $\psi\colon E^G\to E^H\cup\{\epsilon_E\}$.
It is \emph{injective} if it is injective on the edges it does not send to $\epsilon_E$.
The set of edge matchings is denoted by $\Pi_E(G,H)$.
\end{definition}
Every vertex matching $\pi\in\Pi_V(G,H)$ induces the injective edge matching $e\mapsto\pi(e)$.
An edge matching need not be injective, and need not come from a map on vertices: two edges at a vertex $u$ may lay $u$ onto different vertices.

\begin{definition}[Relaxed geometric graph distance]\label{def:rggd}
For positive constants $C_V,C_E$, $e=(u_1,u_2)\in E^G$ and $f=(v_1,v_2)\in E^H$, the cost of laying $e$ onto $f$ is
\begin{equation}\label{eq:c}
c(e,f)\eqdef C_E\bigl|\,|e|-|f|\,\bigr|+C_V\min\Bigl\{
\tfrac{|u_1-v_1|}{\deg u_1}+\tfrac{|u_2-v_2|}{\deg u_2},\;
\tfrac{|u_1-v_2|}{\deg u_1}+\tfrac{|u_2-v_1|}{\deg u_2}\Bigr\},
\end{equation}
with the degrees taken in $G$, and $c(e,\epsilon_E)\eqdef C_E|e|$.
For $\psi\in\Pi_E(G,H)$ let $\Cost_R(\psi)\eqdef\sum_{e\in E^G}c(e,\psi(e))$, and
\[
\LB(G,H)\eqdef\min_{\psi\in\Pi_E(G,H)}\Cost_R(\psi),\qquad
\RGGD(G,H)\eqdef\max\{\LB(G,H),\LB(H,G)\}.
\]
\end{definition}
Since $\Cost_R(\psi)$ is a sum of terms each of which depends on one edge, the minimum is attained edge by edge:
\begin{equation}\label{eq:lbsum}
\LB(G,H)=\sum_{e\in E^G}\min\{C_E|e|,\,t(e)\},\qquad
t(e)=t_{G,H}(e)\eqdef\min_{f\in E^H}c(e,f),
\end{equation}
with $t(e)=+\infty$ if $E^H=\emptyset$; $t_{H,G}$ is defined symmetrically.

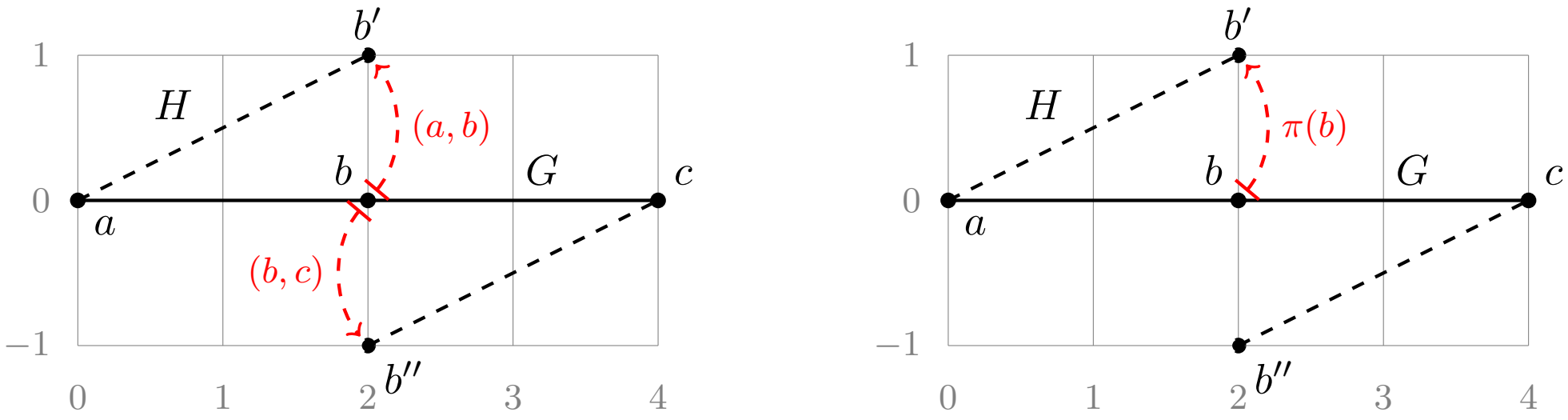
\begin{figure}[H]
\centering
\begin{tikzpicture}[scale=1.2]
  \foreach \X in {0,6} {
    \begin{scope}[shift={(\X,0)}]
      \foreach \i in {0,...,4} { \draw [very thin, gray] (\i,-1) -- (\i,1) node [below=6pt] at (\i,-1) {\footnotesize$\i$}; }
      \foreach \j in {-1,0,1} { \draw [very thin, gray] (0,\j) -- (4,\j) node [left=3pt] at (0,\j) {\footnotesize$\j$}; }
      \filldraw[thick] (0,0) circle (1.2pt) node[anchor=north west] {$a$} --
        (2,0) circle (1.2pt) node[anchor=south east] {$b$} -- node[auto,pos=.6] {$G$} (4,0) circle (1.2pt) node[anchor=south west] {$c$};
      \filldraw[thick,dashed] (0,0) -- node[auto,pos=.45] {$H$} (2,1) circle (1.2pt) node[anchor=south] {$b'$};
      \filldraw[thick,dashed] (2,-1) circle (1.2pt) node[anchor=north west] {$b''$} -- (4,0);
    \end{scope}}
  \draw[red,|->,dashed,thick,shorten >= 0.1cm,shorten <= 0.1cm] (2,0) to[bend right=40] node[auto,swap] {\footnotesize$(a,b)$} (2,1);
  \draw[red,|->,dashed,thick,shorten >= 0.1cm,shorten <= 0.1cm] (2,0) to[bend right=40] node[auto,swap] {\footnotesize$(b,c)$} (2,-1);
  \draw[red,|->,dashed,thick,shorten >= 0.1cm,shorten <= 0.1cm] (8,0) to[bend right=40] node[auto,swap] {\footnotesize$\pi(b)$} (8,1);
\end{tikzpicture}
\caption{For the path $G$ (solid) and the graph $H$ (dashed) with two disjoint edges, $C_V=C_E=1$, we compare the relaxation with a matching.
Left: in $\RGGD$ the edge $(a,b)$ lays $b$ onto $b'$ and the edge $(b,c)$ lays it onto $b''$; each pays half of the displacement of $b$, since $\deg b=2$, and $\RGGD=2.47$.
Right: a matching $\pi$ sends $b$ to a single vertex, so the edges $(b,c)$ and $(b'',c)$ are unmatched, and $\GGD=5.47$.}
\label{fig:relax}
\end{figure}

The division by the degrees is what makes the relaxation a lower bound: a vertex $u$ is an endpoint of $\deg u$ edges, each of which pays only the share $C_V|u-v|/\deg u$ of the displacement of $u$ onto $v$, so that, if all of them lay $u$ onto the same vertex $v$, as a matching does, the shares add up to the vertex term $C_V|u-v|$ of the GGD, counted once.
What is relaxed is that the edges at $u$ need not agree on $v$, and that two edges may choose the same partner (Figure~\ref{fig:relax}; \appref{ex:relax}).

\begin{example}\label{ex:relax}
In Figure~\ref{fig:relax}, all four edges have length $2$ or $\sqrt5$.
From the side of $G$, the edge $(a,b)$ is laid onto $(a,b')$ at cost $(\sqrt5-2)+\frac12|b-b'|$ and $(b,c)$ onto $(b'',c)$ at the same cost, so $\LB(G,H)=2(\sqrt5-2)+1\approx1.47$.
From the side of $H$, the vertices $b'$ and $b''$ have degree $1$ and pay their full displacements, so $\LB(H,G)=2(\sqrt5-2)+2\approx2.47=\RGGD(G,H)$.
A matching, in contrast, must send $b$ to one vertex, say $b'$; then $(b,c)$ and $(b'',c)$ are unmatched, and the best matching costs $|b-b'|+(\sqrt5-2)+2+\sqrt5\approx5.47=\GGD(G,H)$.
\end{example}

\begin{lemma}\label{lem:lb}
$\RGGD(G,H)\le\GGD(G,H)$.
$\RGGD$ is computable in $O(|E^G||E^H|)$ time, is symmetric, and vanishes if and only if $E^G=E^H$ as sets of segments.
\end{lemma}
\begin{proof}
Let $\pi$ be optimal and let $\psi$ be the edge matching it induces.
Distribute the vertex term $C_V|u-\pi(u)|$ of each matched $u$ equally among its $\deg(u)$ incident edges (the term of an isolated matched vertex is nonnegative and dropped).
A matched edge $e$ then carries, together with its own term, at least $c(e,\pi(e))$; an unmatched edge of $G$ carries $C_E|e|=c(e,\epsilon_E)$; shares at unmatched edges and the terms of unmatched edges of $H$ are nonnegative and dropped.
Summing over $E^G$ gives $\Cost(\pi)\ge\Cost_R(\psi)\ge\LB(G,H)$, and symmetrically $\Cost(\pi)\ge\LB(H,G)$.
By \eqref{eq:lbsum}, $\LB$ is computed by evaluating $c(e,f)$ for all pairs of edges, and the remaining claims are immediate ($c(e,f)=0$ forces $f=e$ as a segment).
\end{proof}

\subsection{The injective relaxed distance}
Like the GGD, $\RGGD$ is symmetric and, on $\G_0(\R^d)$, positive (Lemma~\ref{lem:lb}).
It fails the triangle inequality, however (\appref{ex:triangle}).
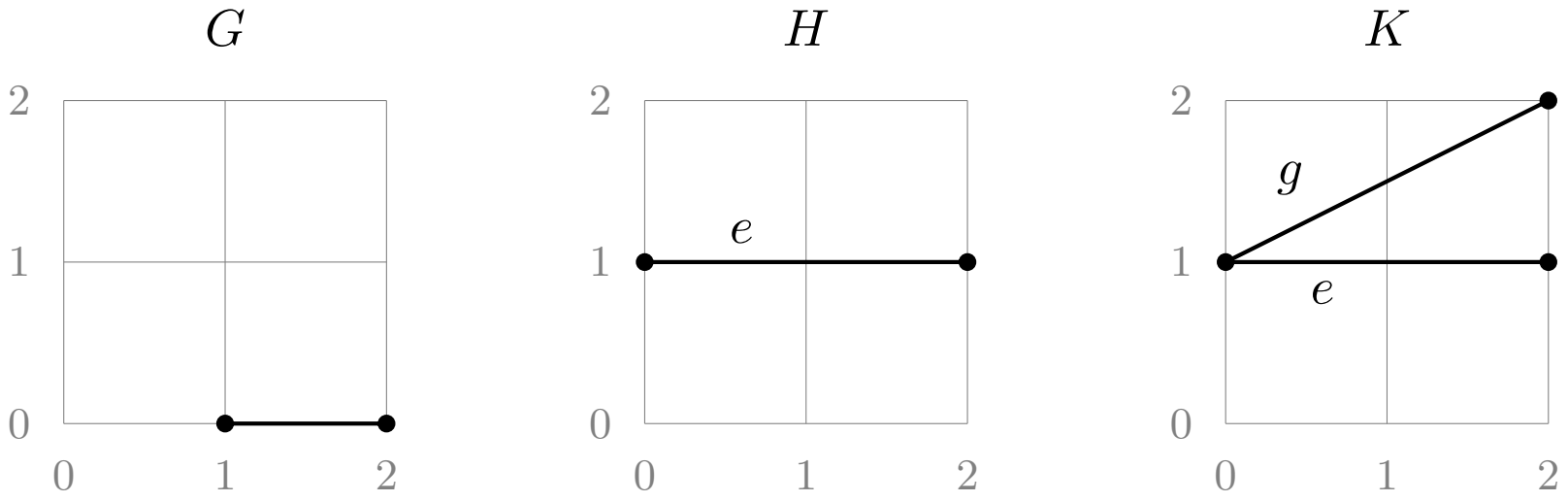
\begin{figure}[H]
\centering
\begin{tikzpicture}[scale=1.1]
  \foreach \X/\N in {0/G,3.6/H,7.2/K} {
    \begin{scope}[shift={(\X,0)}]
      \foreach \i in {0,...,2} { \draw [very thin, gray] (\i,0) -- (\i,2) node [below=4pt] at (\i,0) {\footnotesize$\i$}; }
      \foreach \j in {0,...,2} { \draw [very thin, gray] (0,\j) -- (2,\j) node [left=3pt] at (0,\j) {\footnotesize$\j$}; }
      \node at (1,2.45) {$\N$};
    \end{scope}}
  \filldraw[thick] (1,0) circle (1.2pt) -- (2,0) circle (1.2pt);
  \begin{scope}[shift={(3.6,0)}]
    \filldraw[thick] (0,1) circle (1.2pt) -- node[auto,pos=.3] {$e$} (2,1) circle (1.2pt);
  \end{scope}
  \begin{scope}[shift={(7.2,0)}]
    \filldraw[thick] (0,1) circle (1.2pt) -- node[auto,swap,pos=.3] {$e$} (2,1) circle (1.2pt);
    \filldraw[thick] (0,1) -- node[auto,pos=.3] {$g$} (2,2) circle (1.2pt);
  \end{scope}
\end{tikzpicture}
\caption{The relaxed distance violates the triangle inequality: with $C_V=C_E=1$, $\RGGD(G,H)=2$ and $\RGGD(H,K)=\sqrt5-1\approx1.24$, but $\RGGD(G,K)=2+\sqrt5\approx4.24$.
}
\label{fig:triangle}
\end{figure}
\begin{example}\label{ex:triangle}
Let $G$ be the unit segment from $(1,0)$ to $(2,0)$, $H$ the segment $e$ from $(0,1)$ to $(2,1)$, and $K$ the graph with the edges $e$ and $g$ from $(0,1)$ to $(2,2)$ (Figure~\ref{fig:triangle}), with $C_V=C_E=1$.
Laying $e$ onto the edge of $G$, or conversely, costs more than deleting it, so $\LB(G,H)=1$, $\LB(H,G)=|e|=2$ and $\RGGD(G,H)=2$.
In $K$ both edges are laid onto $e$: $e$ onto itself at no cost, and $g$ at cost $C_E(|g|-|e|)+C_V\bigl(0/\deg_K(0,1)+|(2,2)-(2,1)|\bigr)=(\sqrt5-2)+1$, so $\RGGD(H,K)=\sqrt5-1\approx1.24$: two edges of $K$ share the partner $e$.
Both edges of $K$ are far from the edge of $G$ and are deleted, so $\RGGD(G,K)=\LB(K,G)=2+\sqrt5\approx4.24>2+1.24$.
The GGD, a metric, gives $3$, $\sqrt5$ and $3+\sqrt5$, with equality in the triangle inequality: a matching cannot use $e$ twice.
\end{example}

For a lower bound this is immaterial, but metric-tree indexing and other arguments that use the triangle inequality need a metric.
The violation comes from two edges choosing one partner, and requiring injectivity restores the triangle inequality.
The price is an assignment problem instead of independent minima, and a share of the displacement that cannot depend on the degrees: a ground cost may see them, but no share given by a symmetric weight of the degrees of the two endpoints gives both a lower bound and the triangle inequality with more than $1/\Delta$ of the displacement (\appref{rem:degrees}), so the degree is replaced by a fixed bound $\Delta$.

\begin{definition}[Injective relaxed distance]\label{def:rggdD}
Fix $\Delta\in\mathbb{N}$ and positive constants $C_V,C_E$.
For segments $e=\overline{u_1u_2}$ and $f=\overline{v_1v_2}$ of $\R^d$ let $\delta(e,f)\eqdef\min\{|u_1-v_1|+|u_2-v_2|,\ |u_1-v_2|+|u_2-v_1|\}$ and
\[
d_\Delta(e,f)\eqdef\min\Bigl\{C_E\bigl|\,|e|-|f|\,\bigr|+\frac{C_V}{\Delta}\,\delta(e,f),\ C_E(|e|+|f|)\Bigr\}.
\]
Put $d_\Delta(e,\epsilon_E)=d_\Delta(\epsilon_E,e)\eqdef C_E|e|$.
For an injective edge matching $\psi$ let
\[
\Cost_\Delta(\psi)\eqdef\sum_{e\in E^G}d_\Delta(e,\psi(e))+\sum_{f\in E^H\setminus\psi(E^G)}C_E|f|,
\]
and $\RGGDdelta(G,H)\eqdef\min_\psi\Cost_\Delta(\psi)$ over the injective $\psi\in\Pi_E(G,H)$.
\end{definition}
In other words, $\RGGDdelta$ is an earth mover's distance between the edge sets, with unit masses and deletions, in the spirit of the Graph Mover's Distance of \cite{Majhi2023GMD}.
Unlike the Graph Mover's Distance~\cite{Majhi2023GMD}, which compares the stars of vertices and has to order their edges, $\RGGDdelta$ needs no ordering, as $\delta$ compares two edges in either orientation.
$\RGGD$ drops one marginal constraint of the transport that defines $\RGGDdelta$, as the relaxed word mover's distance of \cite{Kusner2015} does for the word mover's distance, whence its name.

\begin{proposition}\label{prop:rggdD}
\begin{enumerate}
\item $\RGGDdelta$ is a metric on $\G_0(\R^d)$, computable in $O\bigl((|E^G|+|E^H|)^3\bigr)$ time.
\item If $G$ and $H$ have maximum degree at most $\Delta$, then $\RGGDdelta(G,H)\le\GGD(G,H)$.
\end{enumerate}
\end{proposition}
\begin{proofof}{Proposition~\ref{prop:rggdD}}
(1) The function $\delta$ is the cost of a minimum perfect matching between the endpoint sets of $e$ and $f$, and composing matchings shows that it is a metric on segments.
So is $a(e,f)=C_E||e|-|f||+(C_V/\Delta)\delta(e,f)$, which vanishes only if $e=f$.
Add to the segments a point $\epsilon_E$ at distance $C_E|e|$ from every segment $e$.
Since $a(e,g)\ge C_E(|e|-|g|)$, every path from $e$ through $\epsilon_E$ to $f$ in this complete weighted graph has length at least $C_E(|e|+|f|)$, and every path from $e$ to $\epsilon_E$ length at least $C_E|e|$; so $d_\Delta$, with its values at $\epsilon_E$, is the shortest-path metric of the graph, a metric.
Pad $E^G$ with $|E^H|$ copies of $\epsilon_E$ and $E^H$ with $|E^G|$ copies; injective edge matchings correspond to bijections between the padded sets, with $d_\Delta(\epsilon_E,\epsilon_E)=0$, and $\Cost_\Delta$ to the sum of $d_\Delta$ over the bijection.
A minimum-cost bijection between multisets of equal size, with a metric ground cost, is a metric on such multisets, as for the Wasserstein distances between persistence diagrams and their diagonal \cite{CohenSteiner2010} and the earth mover's distance of \cite{PeleWerman2009}: padding all three sets to a common size does not change the minima, as extra copies of $\epsilon_E$ match each other at cost $0$, and bijections compose.
If $\RGGDdelta(G,H)=0$, every edge of either graph is matched to an equal segment, so $E^G=E^H$ and $G=H$ on $\G_0(\R^d)$.
The minimum is a linear assignment problem of size $|E^G|+|E^H|$, solved in cubic time \cite{EdmondsKarp1972}.
(2) Let $\pi$ be an optimal matching.
The edge matching induced by $\pi$ is injective, as $\pi$ is injective on vertices.
A matched edge $e=(u_1,u_2)$ has $d_\Delta(e,\pi(e))\le C_E||e|-|\pi(e)||+(C_V/\Delta)(|u_1-\pi(u_1)|+|u_2-\pi(u_2)|)$, and summed over the matched edges the second terms are at most $\sum_u(\deg u/\Delta)\,C_V|u-\pi(u)|\le\sum_uC_V|u-\pi(u)|$.
Unmatched edges pay the same in both costs, so $\RGGDdelta(G,H)\le\Cost(\pi)=\GGD(G,H)$.
\end{proofof}
\begin{remark}[the share $1/\Delta$ is the largest possible]\label{rem:degrees}
Let $d\ge2$ and let $w(a,b)=w(b,a)>0$ for $a,b\le\Delta$.
Replace $(C_V/\Delta)\,\delta(e,f)$ in $d_\Delta$ by $C_V$ times the minimum, over the two orientations, of $\sum_iw(\deg u_i,\deg v_i)|u_i-v_i|$, with the degrees taken in the respective graphs, and call the resulting distance $R_w$.
If $R_w\le\GGD$ and $R_w$ satisfies the triangle inequality on the graphs of maximum degree at most $\Delta$, then $w(a,b)\le1/\Delta$ for all $a,b$.
First, let $G$ be a star with $\Delta$ edges and $H$ the same star with its centre moved by a small $\zeta$.
The GGD is at most $C_V\zeta$ plus the changes of length, and for small $\zeta$ the relaxation pays $\Delta\,w(\Delta,\Delta)\,C_V\zeta$ plus the same changes of length, since every other pairing and every deletion costs at least a constant; so $w(\Delta,\Delta)\le1/\Delta$.
Second, let $G$ be a segment $e$ with extra edges of length $\eta$ that give its endpoints degree $a$, let $K$ be its translate by a small $\zeta$ with extra edges giving degree $b$, and let $G'\supseteq G$ and $K'\supseteq K$ have degree $\Delta$ at these endpoints.
Then $R_w(G,G')$ and $R_w(K',K)$ are $O(\eta)$, as common edges match themselves with no displacement, and $R_w(G',K')\le2w(\Delta,\Delta)C_V\zeta+O(\eta)$, while $R_w(G,K)\to2w(a,b)C_V\zeta$ as $\eta\to0$; the triangle inequality gives $w(a,b)\le w(\Delta,\Delta)$.
A term that charges a difference of degrees fails the lower bound outright: if $H\subset G$, the GGD charges only the edges of $G$ outside $H$, and the relaxation already pays for those.
Ground costs that see more than the degrees, such as the stars of the Graph Mover's Distance, are not covered.
\end{remark}
On $\Gc$ geometry makes the assignment sparse: pairing $e$ with $f$ is cheaper than deleting both only if $(C_V/\Delta)\,\delta(e,f)<2C_E\min\{|e|,|f|\}$, and $\delta(e,f)$ is at least twice the distance between the midpoints of $e$ and $f$, so only edges $f$ whose midpoints lie within $\Delta C_EL/C_V$ of the midpoint of $e$ need to be considered; a packing argument bounds their number by a constant $Q_E$ depending only on $d$, $\Delta$, $L/s$ and $C_E/C_V$.
Give each $e\in E^G$ and each $f\in E^H$ a private copy of $\epsilon_E$, joined to it at cost $C_E|e|$ or $C_E|f|$, and join the copy of $f$ to the copy of $e$ at cost $0$ whenever $e$ and $f$ are joined; the result is an assignment problem with $2m$ nodes and $O(nQ_E)$ arcs, found by a proximity query, with the same optimum; the costs are sums of Euclidean lengths, and after rounding them to integers of absolute value at most $C$, which changes $\RGGDdelta$ by at most $2mC_EL/C$, cost scaling solves the assignment in $O(\sqrt n\,nQ_E\log(nC))$ time \cite{GabowTarjan1989}; with $C$ polynomial in $n$, that is, costs of $O(\log n)$ bits and an error of at most $C_ELn^{-k}$ for any fixed $k$, it is solved in $n^{1+o(1)}$ time by the almost-linear minimum-cost flow algorithms, randomized \cite{Chen2022} or deterministic \cite{vdBrand2023}; replacing the scans of a matching algorithm by proximity queries is also what makes such geometric assignments fast in practice \cite{EfratItaiKatz2001,KerberMorozovNigmetov2017}.

\section{A constant-factor bracket on separated graphs}\label{sec:constant}\label{app:constant}On separated graphs the relaxation is within a factor linear in $L/s$ of the GGD.
\begin{theorem}\label{thm:A}
Let $G,H\in\Gc$.
Then
\[
\RGGD(G,H)\;\le\;\GGD(G,H)\;\le\;c\,\RGGD(G,H),\qquad
c\eqdef\Delta+3\max\Bigl\{\frac{4\Delta C_EL}{C_Vs},\frac{L}{s}\Bigr\}.
\]
\end{theorem}
For $G,H\in\Gc$ put $\nu\eqdef\min\{C_Vs/(4\Delta),\,C_Es\}$, and call an edge $e\in E^G$ \emph{good} if $t(e)<\nu$ and \emph{bad} otherwise, and $f\in E^H$ \emph{good from the side of $H$} if $t_{H,G}(f)<\nu$.
The idea is that a good edge pins both of its endpoints: its partner edge in $H$ has its endpoints within $s/4$ of them, and by separation all good edges at a vertex $u$ send $u$ to the same endpoint, so together they induce a genuine matching $\pi_0$.
A bad edge may cost up to $C_EL$ in a matching, and the ratio $C_EL/\nu=\max\{4\Delta C_EL/(C_Vs),\,L/s\}$ gives the factor in $c$; for these relaxations a factor linear in $L/s$ is necessary (Proposition~\ref{prop:sep}).
The factor compares the largest local cost with the least cost of a local error, so it reflects locality; the relaxations certify it from below, by a lower bound and a metric computable in polynomial time.

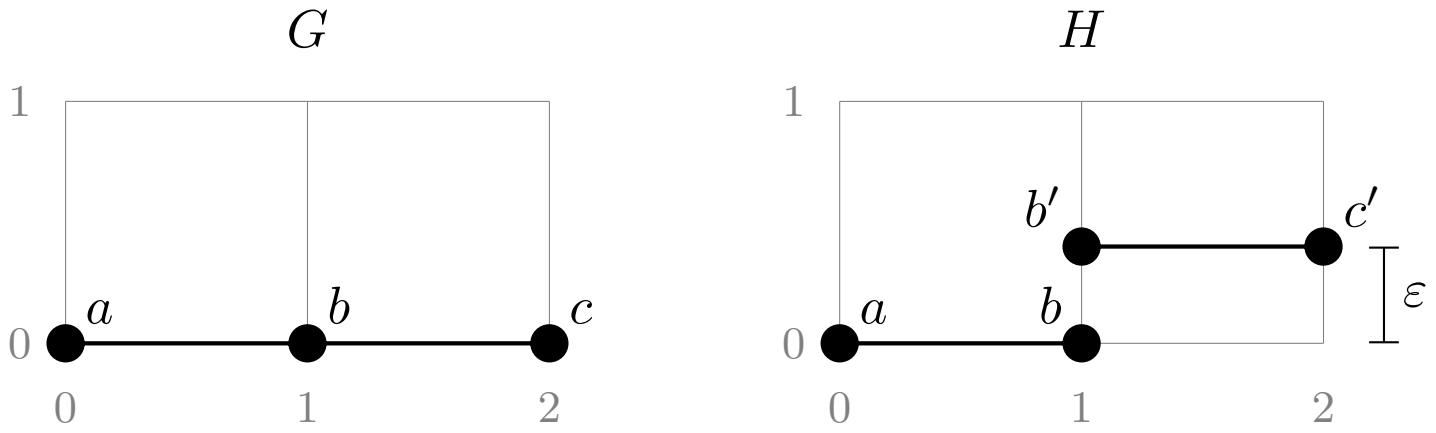
\begin{figure}[H]
\centering
\begin{tikzpicture}[scale=1.6]
  \foreach \X/\N in {0/G,3.2/H} {
    \begin{scope}[shift={(\X,0)}]
      \foreach \i in {0,...,2} { \draw [very thin, gray] (\i,0) -- (\i,1) node [below=6pt] at (\i,0) {\footnotesize$\i$}; }
      \foreach \j in {0,1} { \draw [very thin, gray] (0,\j) -- (2,\j) node [left=3pt] at (0,\j) {\footnotesize$\j$}; }
      \node at (1,1.3) {$\N$};
    \end{scope}}
  \filldraw[thick] (0,0) circle (2pt) node[anchor=south west] {$a$} -- (1,0) circle (2pt) node[anchor=south west] {$b$} -- (2,0) circle (2pt) node[anchor=south west] {$c$};
  \begin{scope}[shift={(3.2,0)}]
    \filldraw[thick] (0,0) circle (2pt) node[anchor=south west] {$a$} -- (1,0) circle (2pt) node[anchor=south east] {$b$};
    \filldraw[thick] (1,0.4) circle (2pt) node[anchor=south east] {$b'$} -- (2,0.4) circle (2pt) node[anchor=south west] {$c'$};
    \draw[|-|] (2.25,0) -- node[auto,swap] {$\varepsilon$} (2.25,0.4);
  \end{scope}
\end{tikzpicture}
\caption{The graphs of Proposition~\ref{prop:sep}: every edge of either graph has a translate at distance at most $\varepsilon$ in the other, but the two edges of $G$ share $b$ and those of $H$ are disjoint.}
\label{fig:sep}
\end{figure}

\begin{proof}
For $e\in E^G$ let $f(e)$ be an edge attaining $t(e)$, with the orientation attaining the minimum in \eqref{eq:c} (any choice: for good edges the vertices below do not depend on it, by separation); this assigns to each endpoint $u$ of a good $e$ a vertex $v(u,e)$ of $H$ with
\begin{equation}\label{eq:disp}
|u-v(u,e)|\le\deg(u)\,t(e)/C_V<\Delta\nu/C_V\le s/4 .
\end{equation}

\emph{Step 1: the good edges induce a matching.}
If $e,e'$ are good edges at $u$, then $|v(u,e)-v(u,e')|<s/2<s$, so $v(u,e)=v(u,e')$ by separation in $H$; call this vertex $\pi_0(u)$.
If $\pi_0(u)=\pi_0(u')$ for $u\neq u'$, then $|u-u'|<s/2$, contradicting separation in $G$.
So $\pi_0\in\Pi_V(G,H)$, with $\pi_0(u)=\epsilon_V$ if $u$ has no good edge, and $\pi_0(e)=f(e)$ for every good edge $e$.

\emph{Step 2: cost of $\pi_0$.}
We bound each term of $\Cost(\pi_0)$.
(i) Vertex terms and length terms of good edges: for every $u$ with $\pi_0(u)\neq\epsilon_V$ let $g(u)\ge1$ be the number of good edges at $u$; then $C_V|u-\pi_0(u)|\le\Delta\,g(u)\,C_V|u-\pi_0(u)|/\deg(u)$, and summing over $u$ and rearranging by good edges,
\begin{multline*}
\sum_{u}C_V|u-\pi_0(u)|+\sum_{e\text{ good}}C_E\bigl||e|-|f(e)|\bigr|\\
\le\Delta\sum_{e\text{ good}}c(e,f(e))=\Delta\sum_{e\text{ good}}t(e)\le\Delta\,\LB(G,H),
\end{multline*}
where the last inequality uses $t(e)<\nu\le C_Es\le C_E|e|$ for good $e$, so that $e$ contributes $t(e)$ to $\LB(G,H)$.
(ii) Bad edges of $G$: each pays at most $C_EL$ in any matching (matched or not) and contributes $\min\{C_E|e|,t(e)\}\ge\min\{C_Es,\nu\}=\nu$ to $\LB(G,H)$.
Hence their total is at most $(C_EL/\nu)\LB(G,H)$.
(iii) Unmatched edges $f$ of $H$.
If $f$ is bad from the side of $H$ it contributes at least $\nu$ to $\LB(H,G)$.
If $f$ is good from the side of $H$, let $e'\in E^G$ attain $t_{H,G}(f)$.
If $e'$ were good (from the side of $G$), then $f(e')$ and $f$ would both have endpoints within $s/4$ of the endpoints of $e'$, hence within $s/2$ of each other, so $f(e')=f$ and $f$ would be matched by $\pi_0$.
So $e'$ is bad, and it contributes at least $\nu$ to $\LB(G,H)$; moreover two distinct good $f,f'$ cannot share the same $e'$, by the same separation argument.
Hence the unmatched edges of $H$ pay at most $(C_EL/\nu)(\LB(G,H)+\LB(H,G))$ in total.
Adding up, with $\LB(G,H),\LB(H,G)\le\RGGD$ and $C_EL/\nu=\max\{4\Delta C_EL/(C_Vs),L/s\}$,
\[
\GGD\le\Cost(\pi_0)\le\Delta\RGGD+\frac{C_EL}{\nu}\RGGD+\frac{2C_EL}{\nu}\RGGD. \qedhere
\]
\end{proof}
The same argument bounds the injective relaxation.
\begin{corollary}\label{cor:rggdD}
Let $G,H\in\Gc$.
Then
\[
\RGGDdelta(G,H)\le\GGD(G,H)\le c\,\RGGDdelta(G,H),
\]
with $c$ the constant of Theorem~\ref{thm:A}.
Hence $\RGGDdelta$, a metric on $\G_0(\R^d)$ computable in polynomial time, is equivalent to $\GGD$ on $\Gc$ up to the factor~$c$.
\end{corollary}
\begin{proofof}{Corollary~\ref{cor:rggdD}}
The first inequality is Proposition~\ref{prop:rggdD}(2).
Let $c_\Delta(e,f)=C_E||e|-|f||+(C_V/\Delta)\delta(e,f)$, and define $t_\Delta$ and $\LB_\Delta$ as $t$ and $\LB$ with $c$ replaced by $c_\Delta$.
In an optimal injective edge matching every $e\in E^G$ pays $C_E|e|$ or $d_\Delta(e,\psi(e))\ge\min\{t_\Delta(e),C_E|e|\}$, so $\RGGDdelta(G,H)\ge\LB_\Delta(G,H)$, and symmetrically $\RGGDdelta(G,H)\ge\LB_\Delta(H,G)$.
The proof of Theorem~\ref{thm:A} uses the cost $c$ only in \eqref{eq:disp}, which holds for $c_\Delta$ since $c_\Delta(e,f)\ge C_V|u-v|/\Delta$ for an endpoint $u$ laid onto $v$, and in Step~2(i), where $C_V|u-\pi_0(u)|\le g(u)\,\Delta\,C_V|u-\pi_0(u)|/\Delta$ rearranges in the same way to $\Delta\sum_{e\text{ good}}c_\Delta(e,f(e))$.
Step~2(iii) uses the analogue of \eqref{eq:disp} from the side of $H$, which holds for $c_\Delta$ in the same way. The rest of the proof is unchanged, so $\GGD(G,H)\le c\max\{\LB_\Delta(G,H),\LB_\Delta(H,G)\}\le c\,\RGGDdelta(G,H)$.
\end{proofof}
The matching $\pi_0$ of the proof of Theorem~\ref{thm:A} is itself an approximation.
\begin{corollary}[approximation for every $L/s$]\label{cor:approx}
For $G,H\in\Gc$, the matching $\pi_0$ of the proof of Theorem~\ref{thm:A} costs at most $c\,\GGD(G,H)$ and is computed in $O((n+m)\log n)$ time for fixed $d$ (\appref{app:ptas}); so the GGD is approximable within $O(\Delta(1+C_E/C_V)L/s)$.
\end{corollary}
\begin{proof}
By the proof of Theorem~\ref{thm:A} and Lemma~\ref{lem:lb},
\[
\Cost(\pi_0)\le c\,\RGGD(G,H)\le c\,\GGD(G,H),
\]
and $c\le15\Delta(1+C_E/C_V)L/s$ as $L\ge s$; the good edges and $\pi_0$ are found in $O((n+m)\log n)$ time (\cref{app:ptas}).
\end{proof}
$\RGGD$ is the tighter bound on our data, and $\RGGDdelta$ the metric; for both, the dependence on $L/s$ cannot be avoided.\begin{proposition}[tightness for the relaxations]\label{prop:sep}
For every $\varepsilon\in(0,1]$ there are plane geometric graphs $G,H$ of maximum degree $2$ with unit edge lengths and separation $s=\varepsilon$ such that $\RGGD(G,H)\le 2C_V\varepsilon$, $\RGGDdelta(G,H)\le C_V\varepsilon$ for $\Delta=2$, and $\GGD(G,H)\ge 2C_E$.
In particular the constants of Theorem~\ref{thm:A} and Corollary~\ref{cor:rggdD} are at least $(C_E/C_V)(L/s)$, so the dependence of $c$ on $L/s$ is tight up to a factor $O(\Delta)$ when $C_E\ge C_V$.
\end{proposition}
\begin{proofof}{Proposition~\ref{prop:sep}}
Let $G$ be the path $a=(0,0)$, $b=(1,0)$, $c=(2,0)$, and let $H$ have the vertices $a,b,b'=(1,\varepsilon),c'=(2,\varepsilon)$ and the two edges $(a,b)$ and $(b',c')$ (Figure~\ref{fig:sep}); all four edges have unit length.
The injective edge matching $(a,b)\mapsto(a,b)$, $(b,c)\mapsto(b',c')$ costs $(C_V/2)(|b-b'|+|c-c'|)=C_V\varepsilon$ in $\RGGDdelta$ with $\Delta=2$, as both edges keep their lengths.
Matching $(a,b)$ to $(a,b)$ and $(b,c)$ to $(b',c')$ edge by edge gives $t((a,b))=0$ and $t((b,c))\le C_V(\varepsilon/2+\varepsilon)$, so $\LB(G,H)\le\frac32C_V\varepsilon$, and symmetrically $\LB(H,G)\le2C_V\varepsilon$.
On the other hand both edges of $G$ contain $b$, and the two edges of $H$ are disjoint, so no matching matches both edges of $G$; then at least one edge of $G$ and, since $H$ has two edges, at least one edge of $H$ are unmatched, whence $\GGD\ge2C_E$.
\end{proofof}

With \cite[Prop.~18]{MajhiWenk2024}, the bracket extends to the geometric edit distance.
\begin{corollary}[geometric edit distance]\label{cor:ged}
For the geometric edit distance $\mathrm{GED}$ of Section~\ref{sec:prelim}, $\RGGD\le\mathrm{GED}$ always, and on $\Gc$, $\mathrm{GED}\le(1+\Delta C_E/C_V)\,c\,\RGGD$.
\end{corollary}
\begin{proofof}{Corollary~\ref{cor:ged}}
The first inequality is Lemma~\ref{lem:lb} with $\GGD\le\mathrm{GED}$, and the second is Theorem~\ref{thm:A} with $\mathrm{GED}\le(1+\Delta C_E/C_V)\GGD$ \cite[Prop.~18]{MajhiWenk2024}.
\end{proofof}

\section{A PTAS}\label{sec:ptas}
The scheme cuts $\R^d$ by slabs into regions and matches the vertices of $G$ in each region exactly, by a sweep (Section~\ref{sec:alg}).
In the shifting strategies of \cite{HochbaumMaass1985,Baker1994,Hunt1998,HarPeledQuanrud2015}, the vertices in the slabs would be left unmatched, and the best of several shifts of the slabs taken.
For the GGD this is too expensive: if $G=H$ the optimum is $0$, but every unmatched vertex leaves its edges unmatched.
Instead we match the vertices of $G$ in the slabs by $\pi_0$ (Section~\ref{sec:constant}), which the good edges force: a matching that disagrees with $\pi_0$ at a vertex pays for it nearby (Lemma~\ref{lem:dev}).
So the optimum pays for the disagreements in the slabs, every vertex lies in a slab for few of the shifts, and for the best shift the loss is a small fraction of the optimum.
For aligning protein contact maps, a maximization, a scheme likewise exponential in such ratios is known~\cite{XuJiaoBerger2007}; the forced boundary is what a minimization needs.

Throughout this section $G,H\in\Gc$, $r$ and $Q$ are as in Lemma~\ref{lem:local}, $\rho=\max\{L,2r\}=L\max\{1,4\Delta C_E/C_V\}$ and $\nu$ is as in Section~\ref{sec:constant}; note $C_EL/\nu=\rho/s$.

\subsection{The forced assignment}\label{sec:forced}
Write $F(u)=\pi_0(u)$, possibly $\epsilon_V$, for the matching $\pi_0$ of Section~\ref{sec:constant}; recall $|u-\pi_0(u)|<s/4$ wherever $\pi_0(u)\neq\epsilon_V$.
We say that a matching $\pi$ \emph{deviates} at $u$ if $\pi(u)\neq F(u)$ (both sides possibly $\epsilon_V$).
Let $\ell_\pi(u)$ be the cost local to $u$: its vertex term, the terms of the edges at $u$, and the shares of the vertex terms of its neighbours; then $\sum_u\ell_\pi(u)\le2\Cost(\pi)$ (\appref{app:ptas}).

\begin{lemma}[deviation is expensive]\label{lem:dev}
If a matching $\pi$ deviates at $u$, then $\ell_\pi(u)\ge\nu$.
\end{lemma}
\begin{proof}
If $u$ has a good edge $e$ and $\pi(u)=v'\in V^H$ with $v'\neq\pi_0(u)$, then $|v'-\pi_0(u)|\ge s$, so $|u-v'|\ge s-s/4$ and $\ell_\pi(u)\ge\frac34C_Vs$.
If $u$ has a good edge and is unmatched by $\pi$, then $e$ is unmatched and $\ell_\pi(u)\ge C_E|e|\ge C_Es$.
If $u$ has no good edge, then $u$ has an edge $e$ (as $G\in\G_0(\R^d)$), and every edge at $u$ is bad, i.e.\ $\min\{C_E|e|,t(e)\}\ge\nu$; the accounting in the proof of Lemma~\ref{lem:lb} charges to $e$ a quantity which is at most the term of $e$ in $\Cost(\pi)$ plus the shares $C_V|u_i-\pi(u_i)|/\deg(u_i)$ of its two endpoints, both in $\ell_\pi(u)$, and which is at least $\min\{C_E|e|,t(e)\}\ge\nu$.
Since $\nu\le\frac34C_Vs$ and $\nu\le C_Es$, each case gives at least $\nu$.
\end{proof}

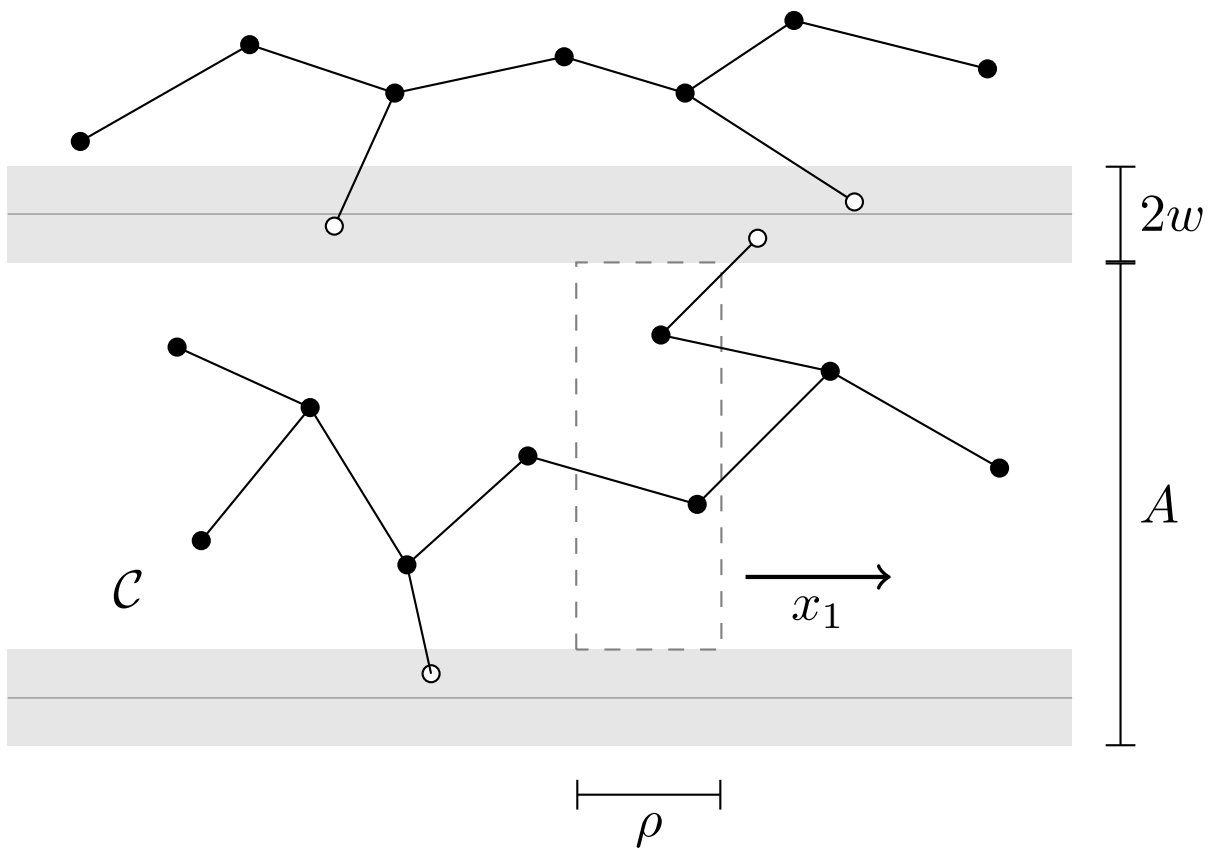
\begin{figure}[H]
\centering
\begin{tikzpicture}[scale=0.8]
  \fill[gray!20] (-0.4,-0.4) rectangle (8.4,0.4); \fill[gray!20] (-0.4,3.6) rectangle (8.4,4.4);
  \draw[very thin, gray] (-0.4,0) -- (8.4,0) (-0.4,4) -- (8.4,4);
  \draw[dashed, gray] (4.3,0.4) rectangle (5.5,3.6);
  \draw (1.2,1.3) -- (2.1,2.4) -- (1.0,2.9) (2.1,2.4) -- (2.9,1.1) -- (3.9,2.0) -- (5.3,1.6) -- (6.4,2.7) -- (5.0,3.0) (6.4,2.7) -- (7.8,1.9);
  \draw (1.6,5.4) -- (2.8,5.0) -- (2.3,3.9) (2.8,5.0) -- (4.2,5.3) -- (5.2,5.0) -- (6.1,5.6) -- (7.7,5.2) (5.2,5.0) -- (6.6,4.1) (0.2,4.6) -- (1.6,5.4) (5.0,3.0) -- (5.8,3.8);
  \foreach \p in {(1.2,1.3),(2.1,2.4),(1.0,2.9),(2.9,1.1),(3.9,2.0),(5.3,1.6),(6.4,2.7),(5.0,3.0),(7.8,1.9),(1.6,5.4),(2.8,5.0),(4.2,5.3),(5.2,5.0),(6.1,5.6),(7.7,5.2),(0.2,4.6)}
    \filldraw \p circle (2pt);
  \foreach \p in {(2.3,3.9),(6.6,4.1),(5.8,3.8),(3.1,0.2)}
    \filldraw[fill=white] \p circle (2pt);
  \draw (3.1,0.2) -- (2.9,1.1);
  \draw[|-|] (8.8,3.6) -- node[auto,swap] {$2w$} (8.8,4.4);
  \draw[|-|] (8.8,-0.4) -- node[auto,swap] {$A$} (8.8,3.6);
  \draw[|-|] (4.3,-0.8) -- node[auto,swap] {$\rho$} (5.5,-0.8);
  \draw[->,thick] (5.7,1.0) -- node[auto,swap] {$x_1$} (6.9,1.0);
  \node at (0.6,0.9) {$\mathcal{C}$};
\end{tikzpicture}
\caption{The scheme of Theorem~\ref{thm:B} in the plane.
Only the coordinates $x_2,\dots,x_d$ are cut: boundary strips of width $2w=\rho$ (shaded) separate columns $\mathcal{C}$ that are unbounded in the direction $x_1$.
The vertices of $G$ in the strips (open) receive the forced value $F(u)$, their image under the matching $\pi_0$ induced by the good edges, possibly $\epsilon_V$; each column is solved exactly by a sweep in the direction $x_1$ whose state is a matching of the vertices in a window of width $\rho$ (dashed).}
\label{fig:grid}
\end{figure}

\subsection{The algorithm}\label{sec:alg}
Fix $\varepsilon\in(0,1)$ and put $w=\rho/2$ and $\chi=\Delta\nu+4\Delta C_EL$.
If $d=1$, put $K=2$ and $\partial_0=\emptyset$: the whole line is one column and no vertex is forced.
Otherwise let $K$ be the smallest even integer with $K\ge4(d-1)\chi/(\nu\varepsilon)$ and $A=Kw$, and for $j=0,\dots,K/2-1$ let the \emph{boundary} $\partial_j$ be the set of points $x$ with $x_i\in[2wj-w,2wj+w)+A\mathbb{Z}$ for some $i\in\{2,\dots,d\}$; its complement consists of \emph{columns}, products of the line in the direction $x_1$ with half-open cubes of side $A-2w$, and points of distinct columns are more than $2w=\rho$ apart.
Let $\Phi_j$ be the set of forced images $F(u)\neq\epsilon_V$ of the vertices $u\in V^G\cap\partial_j$.

\begin{algorithm}[H]
\caption{PTAS for $\GGD$ on $\Gc$ (Theorem~\ref{thm:B})}
\label{alg:ptas}
\KwIn{$G,H\in\Gc$, the parameters $\Delta,s,L$, and $\varepsilon\in(0,1)$}
\KwOut{a matching $\pi$ with $\Cost(\pi)\le(1+\varepsilon)\GGD(G,H)$}
compute the good edges and the matching $\pi_0$ (Section~\ref{sec:constant}), and $F(u)$ for all $u\in V^G$\;
\For{$j=0,\dots,K/2-1$}{
  \lForEach{vertex $u\in V^G\cap\partial_j$}{$\pi_j(u)\gets F(u)$}
  \ForEach{column $\mathcal{C}$}{
    \ForEach{vertex $u_i$ of $G$ in $\mathcal{C}$, in increasing $x_1$}{
      keep the cheapest extension of each matching of the \emph{window}\;
    }
    add a matching of $\mathcal{C}$ of minimum total cost to $\pi_j$\;
  }
}
\Return the $\pi_j$ of minimum cost\;
\end{algorithm}
Algorithm~\ref{alg:ptas} summarizes the scheme; for $d=1$ the loop has a single iteration with $\partial_0=\emptyset$.

\begin{theorem}\label{thm:B}
For $G,H\in\Gc$, fixed $d$ and $\varepsilon\in(0,1)$, Algorithm~\ref{alg:ptas} returns a matching of cost at most $(1+\varepsilon)\GGD(G,H)$ in time
\[
O((n+m)\log n)+n\cdot2^{O\left(\Delta^{d-1}(\rho/s)^{2d-1}\log(2+\rho/s)/\varepsilon^{d-1}\right)},
\]
so it is an EPTAS; for $d=1$ it computes $\GGD(G,H)$ exactly.
\end{theorem}

\begin{proof}[Proof sketch]
Let $\pi^*$ be an optimal matching and fix a shift $j$.
Let $\pi'_j$ agree with $F$ on the boundary $\partial_j$ and with $\pi^*$ elsewhere, except that a vertex whose image under $\pi^*$ is taken by a forced value is left unmatched (Figure~\ref{fig:grid}); $\pi'_j$ is a matching, as $F$ is injective.
Only the boundary vertices $u$ at which $\pi^*$ deviates, and at most one displaced vertex for each, change their images.
The vertex term of $u$ grows by less than $\Delta\nu$, by \eqref{eq:disp}, and each of the at most $2\Delta$ edge terms at the two vertices by at most $2C_EL$, so each deviation loses at most $\chi$, while by Lemma~\ref{lem:dev} it has local cost at least $\nu$:
\[
\Cost(\pi'_j)-\Cost(\pi^*)\le\frac\chi\nu\sum_{u\in V^G\cap\partial_j}\ell_{\pi^*}(u).
\]
A point lies in $\partial_j$ for at most $d-1$ of the $K/2$ shifts, and $\sum_u\ell_{\pi^*}(u)\le2\Cost(\pi^*)$, so on average over the shifts the loss is at most $\frac{4(d-1)\chi}{\nu K}\Cost(\pi^*)\le\varepsilon\,\GGD(G,H)$, by the choice of $K$.
For the best shift, the restriction of $\pi'_j$ to each column is a matching considered by the sweep; the columns are independent, and the sweep is exact on each, as all interactions have range at most $\rho$, so the returned matching costs at most $\Cost(\pi'_j)$.
A window holds $O_d(\Delta^{d-1}(\rho/s)^{2d-1}/\varepsilon^{d-1})$ vertices, each with at most $Q+1$ possible images, which gives the running time; the matchings of the window and the details are in \appref{app:ptas}, where we also show that the scheme runs on a Turing machine with rounded costs.
\end{proof}

\subsection{Localized cost, the sweep, and the proof of Theorem~\ref{thm:B}}\label{app:ptas}For a matching $\pi$ and $u\in V^G$ define
\begin{multline*}
\ell_\pi(u)=C_V|u-\pi(u)|\,[\pi(u)\neq\epsilon_V]
+\sum_{e\ni u}\mathrm{cost}_\pi(e)\\
+\sum_{y\sim u}\frac{C_V|y-\pi(y)|\,[\pi(y)\neq\epsilon_V]}{\deg(y)},
\end{multline*}
where $\mathrm{cost}_\pi(e)$ is $C_E||e|-|\pi(e)||$ if $e$ is matched and $C_E|e|$ otherwise, and $y\sim u$ ranges over the neighbours of $u$.
The quantity $\ell_\pi(u)$ depends only on the restriction of $\pi$ to $u$ and its neighbours, and
\begin{equation}\label{eq:locsum}
\sum_{u\in V^G}\ell_\pi(u)\le 2\,\Cost(\pi),
\end{equation}
since each vertex term is counted once directly and once through its neighbours' shares, and each edge term at most twice.
Moreover, $\pi$ maps the matched edges of $G$ bijectively onto the matched edges of $H$, as it is injective on vertices, so
\begin{equation}\label{eq:costid}
\Cost(\pi)=C_E\vol(H)+\sum_{u\in V^G}\kappa_u(\pi(u))+\sum_{e=(u,y)\in E^G}\phi_e(\pi(u),\pi(y)),
\end{equation}
with $\kappa_u(v)=C_V|u-v|$, $\kappa_u(\epsilon_V)=0$, and $\phi_e(a,b)=C_E||e|-|ab||-C_E|ab|$ if $(a,b)\in E^H$ and $\phi_e(a,b)=C_E|e|$ otherwise; $|\phi_e|\le C_E|e|$.
Every term involves the images of at most two adjacent vertices of $G$, and injectivity only constrains pairs of vertices within $2r$ of each other, which may compete for a vertex of $H$ within $r$ of both (Lemma~\ref{lem:local}).
All interactions therefore have range at most $\rho$.

\emph{The sweep.}
In Algorithm~\ref{alg:ptas}, the window of $u_i$ is $\{u_k:k\le i,\ x_1(u_k)\ge x_1(u_i)-\rho\}$, and a matching of the window sends each of its vertices $u$ to an element of $((V^H\cap B(u))\setminus\Phi_j)\cup\{\epsilon_V\}$, injectively off $\epsilon_V$.
For every such matching the sweep keeps the minimum, over the matchings of the swept vertices $u_1,\dots,u_i$ that extend it, of the sum of the terms of \eqref{eq:costid} of these vertices and of the edges that join two of them or join one of them to a vertex $y\in\partial_j$, taken at $F(y)$.

\emph{Decomposition.}
Let $\pi$ agree with $F$ on $\partial_j$ and map the other vertices of $G$ to candidates in $(B(u)\setminus\Phi_j)\cup\{\epsilon_V\}$.
In \eqref{eq:costid}, a term $\phi_e$ with both endpoints in $\partial_j$ is a constant; one with a single endpoint $y$ outside $\partial_j$ depends on $\pi(y)$ only; and one with both endpoints outside $\partial_j$ joins two vertices within $L\le\rho$ of each other, hence in the same column.
Injectivity holds among the forced values ($\pi_0$ is injective), between forced and other values (the forced images are excluded), between vertices of distinct columns (their candidate balls of radius $r\le\rho/2$ are disjoint), and is imposed within the window inside a column.
So $\Cost(\pi)$ is a constant plus a sum over the columns, each depending only on the matching of that column, and the columns are optimized independently.
Within a column, every term and every injectivity constraint that involves $u_{i+1}$ and an earlier $u_k$ has $|u_{i+1}-u_k|\le\rho$, hence $x_1(u_k)\ge x_1(u_{i+1})-\rho$: $u_k$ is in the window, and vertices that leave the window interact with no later vertex.
The sweep is therefore exact for each column.

\emph{Running time.}
A window lies in a box with one side $\rho$ and $d-1$ sides $A$, so, by a packing argument with disjoint balls of radius $s/2$, it contains at most $N=c_d(1+\rho/s)(1+A/s)^{d-1}$ vertices, $c_d=2^d/\omega_d$ with $\omega_d$ the volume of the unit ball.
A step of the sweep extends at most $(Q+1)^{N}$ matchings of the window by one of at most $Q+1$ images, in $O(N+\Delta)$ time each; the columns partition the vertices, and there are $K/2$ shifts.
The good edges and $\pi_0$ can be computed in $O((n+m)\log n)$ time: an edge $e$ can only be good through an edge $f$ whose endpoints are within $s/4$ of those of $e$, which a grid of side $s$ finds: the cells of the vertices, floors of rational numbers, are sorted in $O(n\log n)$ time, and each edge then has $O(1)$ candidate cells for fixed $d$, each found by binary search.
Sorting the vertices once by $x_1$ and by the strips of width $2w$, the columns of every shift are obtained by merging $K/2$ sorted lists, in $O(n\log K)$ time per shift. The total is $O((n+m)\log n)+O\bigl(Kn(N+\Delta)(Q+1)^{N+1}\bigr)$.
\begin{proof}[Proof of Theorem~\ref{thm:B}]
Let $\pi^*$ be an optimal matching; by Lemma~\ref{lem:local} it is local.
Fix a $j$ and let $\mathcal{D}\subseteq V^G\cap\partial_j$ be the set of boundary vertices at which $\pi^*$ deviates.
Define $\pi'$ from $\pi^*$ as follows: for every boundary vertex $u$ set $\pi'(u)=F(u)$; if $F(u)=\pi_0(u)=v$ and $v=\pi^*(u')$ for some $u'\neq u$ (then $u\in\mathcal{D}$, and $u'$ is unique), set $\pi'(u')=\epsilon_V$ if $u'$ is interior (if $u'$ is a boundary vertex it receives $F(u')$, and $u'\in\mathcal{D}$ because $F$ is injective); keep $\pi^*$ elsewhere.
Then $\pi'\in\Pi_V(G,H)$: forced values are injective ($\pi_0$ is), they do not collide with the retained values of $\pi^*$ by construction, and the retained values are injective.

\emph{Loss.}
Only the vertices of $\mathcal{D}$ and their displaced partners $u'$ change their assignment, and we charge every change to some $u\in\mathcal{D}$, using \eqref{eq:costid}.
The vertex term of $u'$ only decreases.
The vertex term of $u$ decreases if $F(u)=\epsilon_V$, and also if $\pi^*(u)=v'\neq\pi_0(u)$, since then $|u-v'|\ge|v'-\pi_0(u)|-|u-\pi_0(u)|\ge\frac34s>|u-\pi_0(u)|$; if $\pi^*(u)=\epsilon_V$, it increases by $C_V|u-\pi_0(u)|<\Delta\nu$, by \eqref{eq:disp}.
Each of the at most $2\Delta$ terms $\phi_e$ at $u$ or $u'$ changes by at most $2C_E|e|\le2C_EL$.
So $\Cost(\pi')-\Cost(\pi^*)\le\chi|\mathcal{D}|$ (an edge between two vertices of $\mathcal{D}$ is charged twice, which only weakens the bound).
By Lemma~\ref{lem:dev}, $\ell_{\pi^*}(u)\ge\nu$ for $u\in\mathcal{D}$, hence
\[
\Cost(\pi')-\Cost(\pi^*)\le\frac{\chi}{\nu}\sum_{u\in V^G\cap\partial_j}\ell_{\pi^*}(u).
\]

\emph{Averaging over the shifts.}
For each $i\in\{2,\dots,d\}$ the intervals $[2wj-w,2wj+w)$, $j=0,\dots,K/2-1$, partition $\R/A\mathbb{Z}$, so a fixed point lies in $\partial_j$ for at most $d-1$ of the $K/2$ shifts.
Averaging over $j$ and using \eqref{eq:locsum},
\[
\frac2K\sum_{j<K/2}\Cost(\pi'_j)\le\Cost(\pi^*)+\frac{\chi}{\nu}\cdot\frac{2(d-1)}{K}\cdot2\,\Cost(\pi^*)
\le(1+\varepsilon)\,\GGD(G,H)
\]
by the choice of $K$, so some shift has $\Cost(\pi'_j)\le(1+\varepsilon)\GGD$.
For $d=1$ there is no boundary and $\pi'=\pi^*$.

\emph{The algorithm does at least as well.}
For that shift, $\pi'_j$ agrees with $F$ on the boundary, and its interior assignments use only candidates within $r$ (those of $\pi^*$), avoid the forced images of the boundary vertices (a vertex of $G$ matched by $\pi^*$ to such an image is a displaced partner $u'$ and is unmatched in $\pi'_j$) and are injective, so its restriction to each column is a matching considered by the sweep; by the decomposition, the cost of the returned matching is at most $\Cost(\pi'_j)$.

\emph{Running time.}
With $\rho\ge L\ge s$, $K\le4(d-1)\Delta(1+4\rho/s)/\varepsilon+2=O(d\Delta(\rho/s)/\varepsilon)$, so $A/s=O(d\Delta(\rho/s)^2/\varepsilon)$, $N=O_d\bigl(\Delta^{d-1}(\rho/s)^{2d-1}/\varepsilon^{d-1}\bigr)$ and $\log(Q+1)=O(d\log(2+\rho/s))$, which gives the bound.
On a Turing machine with rational coordinates, every nonzero term of a cost is at least $2^{-\mathrm{poly}}$, as $|\sqrt a-\sqrt b|\ge1/(\sqrt a+\sqrt b)$ for integers $a\ne b$; so rounding all terms to polynomially many bits changes the cost of every matching by less than $\varepsilon$ times the smallest nonzero cost of a matching, and the scheme keeps its guarantee with $1+2\varepsilon$, with $C_V$, $C_E$ and $s$ rational, in time polynomial in the bit size times the bound of Theorem~\ref{thm:B}. The tests $t(e)<\nu$ that define the good edges and $\pi_0$ are not rounded: each compares a sum of a constant number of square roots of rationals with a rational, which repeated squaring decides exactly in polynomial time.
\end{proof}
\begin{remark}\label{rem:ptas-size}
For $d=2$, $\Delta=2$, $C_E=C_V$, $L=s$ and $\varepsilon=0.1$ the window may still hold up to about $10^5$ vertices, by the packing bound, so the scheme is of theoretical interest only.
Turning the returned matching into an edit path by the construction in the proof of \cite[Prop.~18]{MajhiWenk2024} gives a $(1+\varepsilon)(1+\Delta C_E/C_V)$-approximation of the geometric edit distance on $\Gc$ (compare Corollary~\ref{cor:ged}).
\end{remark}
\subsection{A test of Algorithm~\ref{alg:ptas}}\label{sec:ptas-checks}
Algorithm~\ref{alg:ptas} was implemented as stated, with the parameters of this section, and compared with exact values from a $0$--$1$ program on $1616$ instances in dimensions $1$ to $3$, with up to $47$ vertices per graph.
With the $K$ of Theorem~\ref{thm:B} the returned cost was within the factor $1+\varepsilon$ on all $1127$ instances, and equal to the GGD on all $570$ of them with $d=1$.
On small instances this $K$ leaves some shift without a boundary vertex, so $489$ further instances were run with $K$ between $4$ and $12$, where the strips cut the instance: the returned cost was within the factor $1+4(d-1)\chi/(\nu K)$ that the proof gives for that $K$.
Lemma~\ref{lem:dev}, the inequality \eqref{eq:locsum}, the identity \eqref{eq:costid}, the bound $\chi$ on the cost of one deviation and the independence of the columns were checked on the same instances.
The window of the algorithm limits such a test to small or sparse instances; it tests the statements and is not part of the proof.

\section{Hardness}\label{sec:hard}\label{app:hard}The scheme above cannot be improved in two ways: no scheme is polynomial when $L/s$ grows polynomially (Section~\ref{sec:noptas}), and it cannot be made fully polynomial (Section~\ref{sec:hardbounded}).

\subsection{Unbounded \texorpdfstring{$L/s$}{L/s}: \texorpdfstring{$\mathcal{APX}$}{APX}-hardness}\label{sec:noptas}
\begin{figure}[H]
\centering
\begin{tikzpicture}[scale=1.15]
  \foreach \X in {0,5.6} {
    \begin{scope}[shift={(\X,0)}]
      \foreach \j in {0,...,5} { \draw [very thin, gray] (-0.3,0.6*\j) -- (2.6,0.6*\j); }
      \draw [very thin, gray] (0,-0.3) -- (0,3.3); \draw [very thin, gray] (2,-0.3) -- (2,3.3);
      \filldraw[thick] (0,0) circle (2pt) node[anchor=east] {$z_0$} -- (2,0.6) circle (2pt) -- node[auto,swap,pos=.5] {$G$} (0,1.2) circle (2pt) node[anchor=east] {$z_2$} -- (2,1.8) circle (2pt);
      \filldraw[thick] (0,2.4) circle (2pt) node[anchor=east] {$z_4$} -- (2,3.0) circle (2pt);
      \filldraw[thick,dashed] (0.3,0) circle (2pt) -- (2.3,0.6) circle (2pt) node[anchor=west] {$z_1$};
      \filldraw[thick,dashed] (0.3,1.2) circle (2pt) -- (2.3,1.8) circle (2pt) node[anchor=west] {$z_3$} -- node[auto,pos=.5] {$H$} (0.3,2.4) circle (2pt) -- (2.3,3.0) circle (2pt) node[anchor=west] {$z_5$};
    \end{scope}}
  \draw[|-|] (0,-0.5) -- node[below] {\footnotesize$L$} (2,-0.5);
  \draw[|-|] (3.0,1.8) -- node[right] {\footnotesize$s$} (3.0,2.4);
  \draw[red,|->,dashed,thick,shorten >= 0.1cm,shorten <= 0.1cm] (5.6,0) to[bend left=40] (5.9,1.2);
  \draw[red,|->,dashed,thick,shorten >= 0.1cm,shorten <= 0.1cm] (5.6,1.2) to[bend left=40] (5.9,2.4);
  \draw[red,|->,dashed,thick,shorten >= 0.1cm,shorten <= 0.1cm] (5.6,2.4) to[bend left=60] (5.9,0);
  \draw[red,|->,dashed,thick,shorten >= 0.1cm,shorten <= 0.1cm] (7.6,0.6) to[bend right=40] (7.9,1.8);
  \draw[red,|->,dashed,thick,shorten >= 0.1cm,shorten <= 0.1cm] (7.6,1.8) to[bend right=40] (7.9,3.0);
  \draw[red,|->,dashed,thick,shorten >= 0.1cm,shorten <= 0.1cm] (7.6,3.0) to[bend right=60] (7.9,0.6);
\end{tikzpicture}
\caption{Left: the zigzag drawings $G=Z(\{4,2\})$ (solid) and $H=Z(\{2,4\})$ (dashed, drawn shifted to the right; its vertices coincide with those of $G$), with $\Sigma=6$.
The identity leaves $(z_1,z_2)$ of $G$ and $(z_3,z_4)$ of $H$ unmatched.
Right: $\eta=2$, and shifting the path of four vertices two steps up and the path of two four steps down matches all edges; vertices move at most $4s$ along their lines.}
\label{fig:zigzag}
\end{figure}
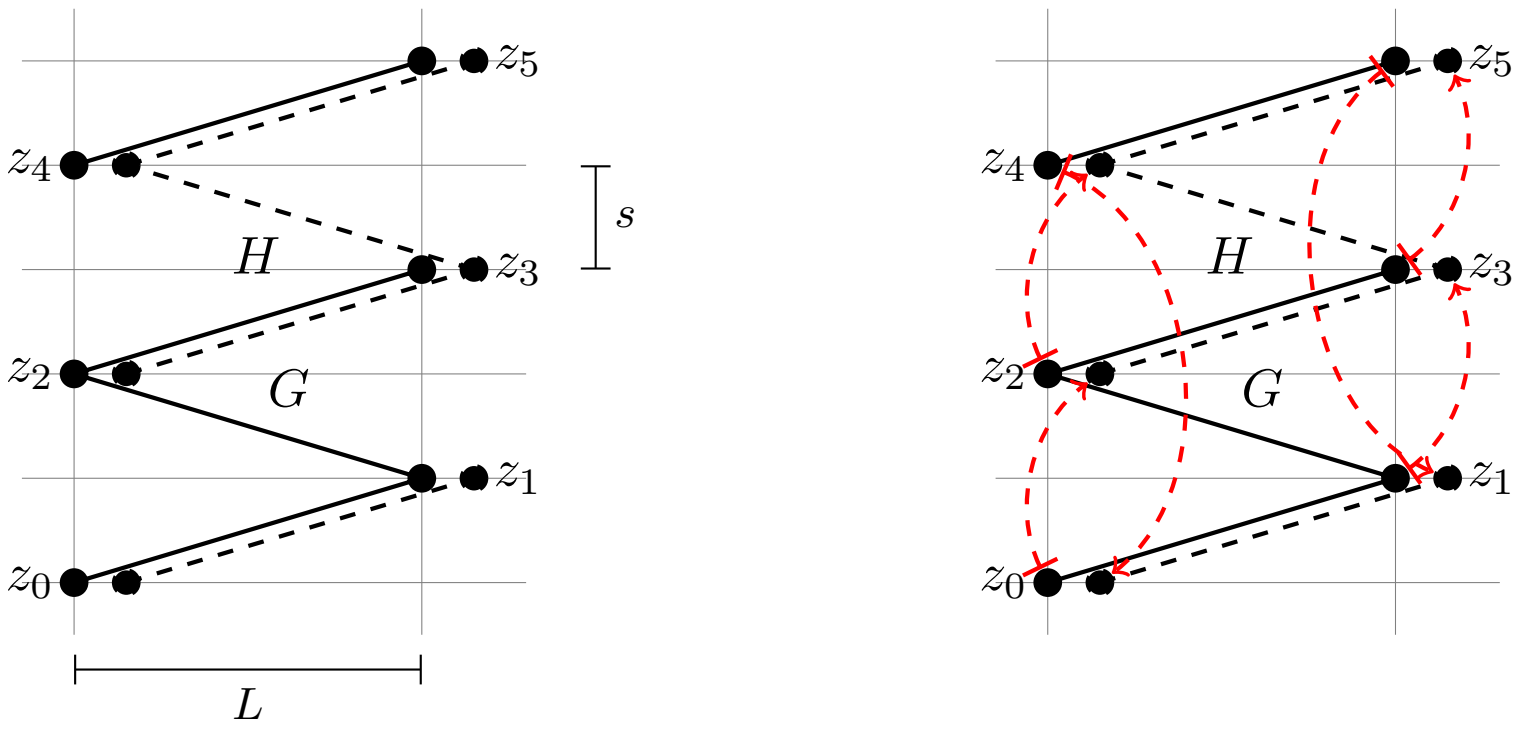

The drawings below zigzag between two rows of vertices, as in the decision reduction of \cite[Prop.~21]{MajhiWenk2024}; what is new is a gap that is a constant fraction of the distance.
For a multiset $S$ of even positive integers with sum $\Sigma$, the \emph{zigzag drawing} $Z(S)$ with parameters $L,s>0$ places vertices $z_0,\dots,z_{\Sigma-1}$ at $z_j=(0,js)$ for even $j$ and $z_j=(L,js)$ for odd $j$, and joins $z_j$ to $z_{j+1}$ except across the boundaries between consecutive blocks of the sizes in $S$, taken in any order.
So $Z(S)$ is a disjoint union of $|S|$ paths (Figure~\ref{fig:zigzag}), plane because non-consecutive edges have disjoint ranges of the second coordinate, with all edges of length $\ell=\sqrt{L^2+s^2}$ and vertex separation $\min\{\ell,2s\}$.
For multisets $S,T$ with the same sum, let $\eta(S,T)$ be the largest size of a partition of $S\uplus T$ into pairs $(S_i,T_i)$ of nonempty sub-multisets with equal sums; a minimum common integer partition of $S$ and $T$ has $|S|+|T|-\eta(S,T)$ parts \cite{ChenLiuLiuJiang2008}.

On zigzag drawings the GGD counts the pairs of $\eta$.
\begin{lemma}[zigzag drawings]\label{lem:zigzag}
Let $S,T$ be multisets of even positive integers with sum $\Sigma$, and $G=Z(S)$, $H=Z(T)$.
Every matching of $G$ to $H$ leaves at least $|S|+|T|-2\eta(S,T)$ edges of the two graphs unmatched, and
\[
C_E\ell\bigl(|S|+|T|-2\eta\bigr)\ \le\ \GGD(G,H)\ \le\ C_E\ell\bigl(|S|+|T|-2\eta\bigr)+C_V\Sigma^2s.
\]
Moreover, from a matching that leaves $U$ edges unmatched, a partition of $S\uplus T$ into at least $(|S|+|T|-U)/2$ pairs with equal sums can be computed in polynomial time.
\end{lemma}
\begin{proofof}{Lemma~\ref{lem:zigzag}}
Call a \emph{piece} a maximal subpath of $G$ with at least one edge all of whose edges are matched.
Consecutive vertices of a piece go to adjacent vertices of $H$, and the matching is injective, so a piece is mapped onto a subpath of a single path of $H$.
In the bipartite multigraph $\mathcal{B}$ whose nodes are the paths of $G$ and of $H$, with an edge for each piece, a component with node sets $S_C\subseteq S$ and $T_C\subseteq T$ has at least $|S_C|+|T_C|-1$ pieces, which contain at most $\min\{\Sigma S_C,\Sigma T_C\}$ vertices, where $\Sigma X$ denotes the sum of a multiset $X$; a piece with $k$ vertices has $k-1$ edges, so the component has at most $\min\{\Sigma S_C,\Sigma T_C\}-|S_C|-|T_C|+1$ matched edges.
If $\Sigma S_C\neq\Sigma T_C$, the minimum is at most $(\Sigma S_C+\Sigma T_C)/2-1$, as all sizes are even.
Let $q$ be the number of components with equal sums.
These, together with the union of the others if it is not empty, which has equal sums too, form a partition as in the definition of $\eta$, so $q\le\eta$.
Summing, at most $\Sigma-|S|-|T|+q$ edges of $G$ are matched, and the two graphs, with $\Sigma-|S|$ and $\Sigma-|T|$ edges, leave $U\ge|S|+|T|-2q\ge|S|+|T|-2\eta$ edges unmatched.
All edges have length $\ell$, so this gives the lower bound, and the partition has at least $q\ge(|S|+|T|-U)/2$ pairs and is computed from the matching in polynomial time.

For the upper bounds, take a partition attaining $\eta$.
For each pair $(S_i,T_i)$ lay the paths of $S_i$ end to end, and likewise those of $T_i$, cut both sequences at the union of their path boundaries, and match the resulting intervals by translation.
This uses at most $\sum_i(|S_i|+|T_i|-1)=|S|+|T|-\eta$ intervals, so at least $\Sigma-|S|-|T|+\eta$ edges of $G$ are matched.
All sizes are even, so a vertex and its image have indices of the same parity and lie on the same line; they are moved by at most $\Sigma s$, and all matched edges have length $\ell$.
\end{proofof}
To bound the integers polynomially, we encode $3$-dimensional matching.
\begin{lemma}[encoding]\label{lem:mcip}
Let $J\ge1$, and consider an instance of maximum $3$-dimensional matching with a set of $n$ elements and a set $\mathcal{T}$ of $t$ triples, in which every element lies in at least one triple and some element in at least two.
In time polynomial in the input for fixed $J$, one can compute multisets $S,T$ of even positive integers at most $n^{O(J^2)}$, with $|S|=t$, $|T|=n+1$ and the same sum, such that
\begin{enumerate}
\item if $\mathcal{T}$ contains $m$ pairwise disjoint triples, then $\eta(S,T)\ge m+1$;
\item from a partition of $S\uplus T$ into $P$ pairs with equal sums, one can compute in polynomial time at least $P-t/J-1$ pairwise disjoint triples of $\mathcal{T}$.
\end{enumerate}
\end{lemma}
\begin{proofof}{Lemma~\ref{lem:mcip}}
Number the elements $1,\dots,n$ and let $h=3J$.
Each element is encoded by a number whose base-$X$ digits are the first $h$ powers of its index: with $X=hn^h+1$, let $\beta(i)=\sum_{j=1}^hi^jX^{j-1}$, and let $c(i)=2(W+\beta(i))$ with $W=3t\max_i\beta(i)+1$, so that $W$ exceeds every sum of at most $3t$ values of $\beta$.
Let $S$ consist of the numbers $c(x)+c(y)+c(z)$ over the triples $\{x,y,z\}\in\mathcal{T}$, and $T$ of the numbers $c(i)$ together with the remainder $a=\Sigma S-\sum_ic(i)$.
If $m_i\ge1$ is the number of triples containing $i$, then $a=2\sum_i(m_i-1)(W+\beta(i))\ge2W>0$, as some $m_i\ge2$.
All numbers are even and at most $n^{O(J^2)}$.
The remainder can equal a code $c(i)$, when exactly one $m_i$ is $2$; it is then a separate, designated element of $T$, and $a\notin T_i$ below means that $T_i$ does not contain that copy.

Consider a pair $(S_i,T_i)$ with equal sums and $a\notin T_i$.
Halving the two sums gives $3|S_i|W+\sigma=|T_i|W+\sigma'$, where $\sigma$ is the sum of $\beta$ over the $3|S_i|$ indices of the triples in $S_i$, with multiplicity, and $\sigma'$ the sum over the $|T_i|$ indices in $T_i$; both are smaller than $W$, so reducing modulo $W$ gives $|T_i|=3|S_i|$ and $\sigma=\sigma'$.
If $|S_i|\le J$, then $\sigma$ adds at most $h$ numbers $\beta(\cdot)$, whose digits are at most $n^h$, so there are no carries, and the $j$th digit of $\sigma$ is the power sum $P_j=\sum i^j$ over the indices of $S_i$, and likewise for $\sigma'$ and $T_i$.
Two multisets of at most $h$ indices with the same power sums $P_1,\dots,P_h$ have the same elementary symmetric functions, by Newton's identities, hence are equal; as the elements of $T_i$ are distinct, the triples of $S_i$ are pairwise disjoint and cover exactly the elements of $T_i$.
The same argument with a single triple shows that distinct triples have distinct numbers in $S$, so the triples of $S_i$ can be read off.

(1) The $m$ disjoint triples, each paired with its three elements, and the remaining triples paired with the remaining elements and $a$, form $m+1$ pairs with equal sums; the last pair has equal sums because the totals are equal, and both of its sides are nonempty, as its sum is at least $a>0$.

(2) Every pair has both sides nonempty.
The pairs that do not contain $a$ and have at most $J$ triples consist of pairwise disjoint triples, and distinct pairs share no element, so together they give pairwise disjoint triples, at least one per pair.
The pairs with more than $J$ triples number fewer than $t/J$, and one pair contains $a$, so at least $P-t/J-1$ pairs, and as many triples, remain.
\end{proofof}
Minimum common integer partition is $\mathcal{APX}$-hard \cite{ChenLiuLiuJiang2008}, as is its analogue for strings \cite{GoldsteinKilmanZheng2005}, but with elements encoded by powers of $4$, too large for path lengths; Lemma~\ref{lem:mcip} trades a loss of $t/J$ pairs for polynomially bounded integers.
The number $\eta(S,T)$ is also the optimum of the maximum zero-sum partition problem on $S\uplus(-T)$ \cite{Fertin2024}; Lemma~\ref{lem:mcip} gives a direct PTAS-reduction, hence $\mathcal{APX}$-hardness.
All our lower bounds are for algorithms on a Turing machine, for the problem whose instances have rational data, whose solutions are the matchings and whose value is their exact cost, which an algorithm need not compute; the reductions are computable there.

\begin{theorem}\label{thm:noptas}
For all constants $C_V,C_E>0$, the GGD is $\mathcal{APX}$-hard, already for plane geometric graphs in $\R^2$ that are disjoint unions of paths, with all edges of the same length and integer coordinates; in the instances of the reduction the ratio of the edge length to the separation grows polynomially, as $n^c$ for any fixed $c>0$ after padding.
In particular, there is a constant $\gamma>0$ such that it is $\mathcal{NP}$-hard to approximate $\GGD$ within the factor $1+\gamma$, and the GGD admits no PTAS on graphs of maximum degree $2$ in the plane unless $\mathcal{P}=\mathcal{NP}$.
\end{theorem}
\begin{proofof}{Theorem~\ref{thm:noptas}}
The instances have integer coordinates, and the map back from matchings only counts unmatched edges, so both maps are computable on a Turing machine.
As the cost of a matching involves square roots, the GGD is not known to lie in $\mathcal{NPO}$; the reduction is a PTAS-reduction for the problem described before Theorem~\ref{thm:noptas}, and it never evaluates a cost.
We give a PTAS-reduction \cite{Crescenzi1997} from maximum $3$-dimensional matching with every element in at most three triples, which is MAX SNP-complete \cite{Kann1991} and hence $\mathcal{APX}$-hard under PTAS-reductions \cite{KMSV1998,CrescenziTrevisan2000}: for every $\varepsilon\in(0,\frac12]$, polynomial-time maps that send an instance $x$ to a pair of graphs and send every matching of cost at most $(1+\delta)\GGD$ for that pair, with $\delta=\varepsilon/63$, to a family of at least $(1-\varepsilon)m^*$ pairwise disjoint triples of $x$, where $m^*$ is the optimum of $x$.
Then $m^*$ is within the factor $1/(1-\varepsilon)\le1+2\varepsilon$ of the returned value, which is what the definition requires after rescaling $\varepsilon$.

Remove the elements that lie in no triple.
If every element lies in exactly one triple, all triples are disjoint and $\mathcal{T}$ is optimal; if $t<11/\varepsilon$, an optimal family is found exhaustively, in time depending on $\varepsilon$ only; in both cases the reduction outputs a fixed pair of graphs and ignores the matching it receives.
Otherwise $n\le3t$, and $m^*\ge t/7$, since a maximal family of disjoint triples meets every triple and each of its triples meets at most six others.
Then take $J=\lceil21/\varepsilon\rceil$, the multisets $S,T$ of Lemma~\ref{lem:mcip}, $s=1$, an integer $L\ge C_V\Sigma^2/C_E$, $G=Z(S)$ and $H=Z(T)$; the construction has polynomial size for fixed $\varepsilon$, and $C_V\Sigma^2s\le C_E\ell$.
By Lemmas~\ref{lem:mcip}(1) and~\ref{lem:zigzag},
\[
\GGD(G,H)\le C_E\ell\bigl(|S|+|T|-2m^*-2\bigr)+C_V\Sigma^2\le C_E\ell\bigl(|S|+|T|-2m^*-1\bigr).
\]
A matching $\pi$ of cost at most $(1+\delta)\GGD(G,H)$ leaves at most $U\le(1+\delta)(|S|+|T|-2m^*-1)$ edges unmatched, as each costs $C_E\ell$.
Lemma~\ref{lem:zigzag} turns $\pi$ into a partition with at least
\[
\tfrac12\bigl(|S|+|T|-U\bigr)\ \ge\ m^*+\tfrac12-\tfrac\delta2\bigl(|S|+|T|\bigr)\ \ge\ m^*+\tfrac12-3\delta t
\]
pairs with equal sums, using $|S|+|T|=t+n+1\le4t+1$, and Lemma~\ref{lem:mcip}(2) turns it into at least
\[
m^*-\tfrac12-3\delta t-\tfrac tJ\ \ge\ m^*-\tfrac\varepsilon3m^*-21\delta m^*-\tfrac{7m^*}J\ \ge\ (1-\varepsilon)\,m^*
\]
pairwise disjoint triples, since $m^*\ge t/7\ge3/(2\varepsilon)$, $21\delta=\varepsilon/3$ and $7/J\le\varepsilon/3$.

For the second statement, there is a constant $\varepsilon_0>0$ such that approximating maximum $3$-dimensional matching with every element in at most three triples within the factor $1+\varepsilon_0$ is $\mathcal{NP}$-hard \cite{Kann1991,ALMSS1998,ChlebikChlebikova2006}; the reduction for $\varepsilon=\min\{\varepsilon_0/2,\frac12\}$ shows the same for $\GGD$ with $\gamma=\delta$, and a PTAS for $\GGD$ would contradict it.

\emph{Padding.}
Fix $c>0$ and add to both graphs the same $k$ translates of one edge of the instance, each farther than $r=2\Delta C_E\ell/C_V$ (Lemma~\ref{lem:local}) from every other vertex.
For any matching of the padded graphs, unmatching every vertex matched to a vertex farther than $r$ away lowers the cost, as in the proof of Lemma~\ref{lem:local}, and then matching every translate to its copy, at no cost, lowers it further; the restriction to the original graphs costs no more than the matching, and the optimum is unchanged.
So the reduction stays a PTAS-reduction, and with $k$ polynomial in the instance the ratio $L/s$, polynomial in the original size, is at most $n_V^c$, where $n_V$ is the number of vertices of the padded graphs.

\emph{Ratio one.}
With $s=L=1$ instead, the edges have length $\ell=\sqrt2$ and the vertex separation is $\min\{\ell,2s\}=\sqrt2$, so $L/s=1$ in the sense of the class, and $C_V\Sigma^2s\le C_E\ell$ holds as soon as $C_E/C_V\ge\Sigma^2/\sqrt2$, which is polynomial in the input.
The argument above is unchanged, so the GGD is $\mathcal{APX}$-hard already at $L/s=1$ when $C_E/C_V$ may grow polynomially; the dependence of Theorem~\ref{thm:B} on $C_E/C_V$, through $\rho/s$, is therefore needed as well.
\end{proofof}

\subsection{Bounded \texorpdfstring{$L/s$}{L/s}: \texorpdfstring{$\mathcal{NP}$}{NP}-hardness}\label{sec:hardbounded}
\begin{figure}[H]
\centering
\begin{tikzpicture}[x=0.195cm,y=0.42cm]
  \foreach \j in {-1,0,...,5} { \draw[very thin, gray] (-1.5,\j) -- (34.5,\j); }
  \draw[thick] (0,0) -- (32,0);
  \foreach \x in {0,4,...,32} \filldraw (\x,0) circle (2pt);
  \draw[thick,dashed] (1,1) -- (33,1);
  \foreach \x in {1,5,...,33} \filldraw[fill=white] (\x,1) circle (2pt);
  \draw[thick,dashed] (-1,-1) -- (23,-1); \draw[thick,dashed] (27,-1) -- (31,-1);
  \foreach \x in {-1,3,...,31} \filldraw[fill=white] (\x,-1) circle (2pt);
  \draw[thick] (8,2) -- (20,2);
  \foreach \x in {8,12,16,20} \filldraw (\x,2) circle (2pt);
  \draw[thick,dashed] (7,3) -- (31,3);
  \foreach \x in {7,11,...,31} \filldraw[fill=white] (\x,3) circle (2pt);
  \draw[thick] (12,4) -- (32,4);
  \foreach \x in {12,16,...,32} \filldraw (\x,4) circle (2pt);
  \draw[thick,dashed] (13,5) -- (33,5);
  \foreach \x in {13,17,...,33} \filldraw[fill=white] (\x,5) circle (2pt);
  \node[anchor=west] at (34.5,0) {\footnotesize $B$};
  \node[anchor=west] at (34.5,1) {\footnotesize $B^+$};
  \node[anchor=west] at (34.5,-1) {\footnotesize $B^-$};
  \node[anchor=east] at (-1.5,2) {\footnotesize $W_1$};
  \node[anchor=east] at (-1.5,3) {\footnotesize $W_1^L\cup W_2^R$};
  \node[anchor=west] at (34.5,4) {\footnotesize $W_2$};
  \node[anchor=west] at (34.5,5) {\footnotesize $W_2^L$};
  \draw[|-|] (0,-1.7) -- node[below] {\footnotesize$\ell$} (4,-1.7);
  \begin{scope}[shift={(50,2)},x=0.036cm,y=0.04cm]
    \draw[very thin,gray] (-50,-50) rectangle (50,50);
    \draw[thick] (-44,-32) -- (36,-32);
    \draw[thick] (-40,-28) -- (-24,-28) -- (-24,0) -- (-50,0);
    \draw[thick] (-8,-28) -- (0,-28) -- (0,50);
    \draw[thick] (14,-28) -- (28,-28) -- (28,0) -- (50,0);
    \node[anchor=north] at (-4,-34) {\footnotesize bar};
    \node[anchor=west] at (1,38) {\footnotesize $n_v$};
    \node[anchor=north] at (0,-50) {\footnotesize free side};
    \node[anchor=south] at (34,1) {\footnotesize $h_v$};
  \end{scope}
\end{tikzpicture}
\caption{Left: a bar $B$ with a port $W_1$ and a wire $W_2$ relaying it, for $M=2$; $G$ is solid, $H$ is dashed with open vertices.
The line $W_1^R$ lies inside $B^+$, the row above $W_1$ holds $W_1^L\cup W_2^R$, which share exactly three vertices, and $B^-$ lacks its removed edge.
Right: schematic of the tile of a vertex of degree $3$: the three chains leave the bar on the side opposite to the free side of the drawing and reach the tile sides on its centre lines.}
\label{fig:hb-gadget}
\end{figure}
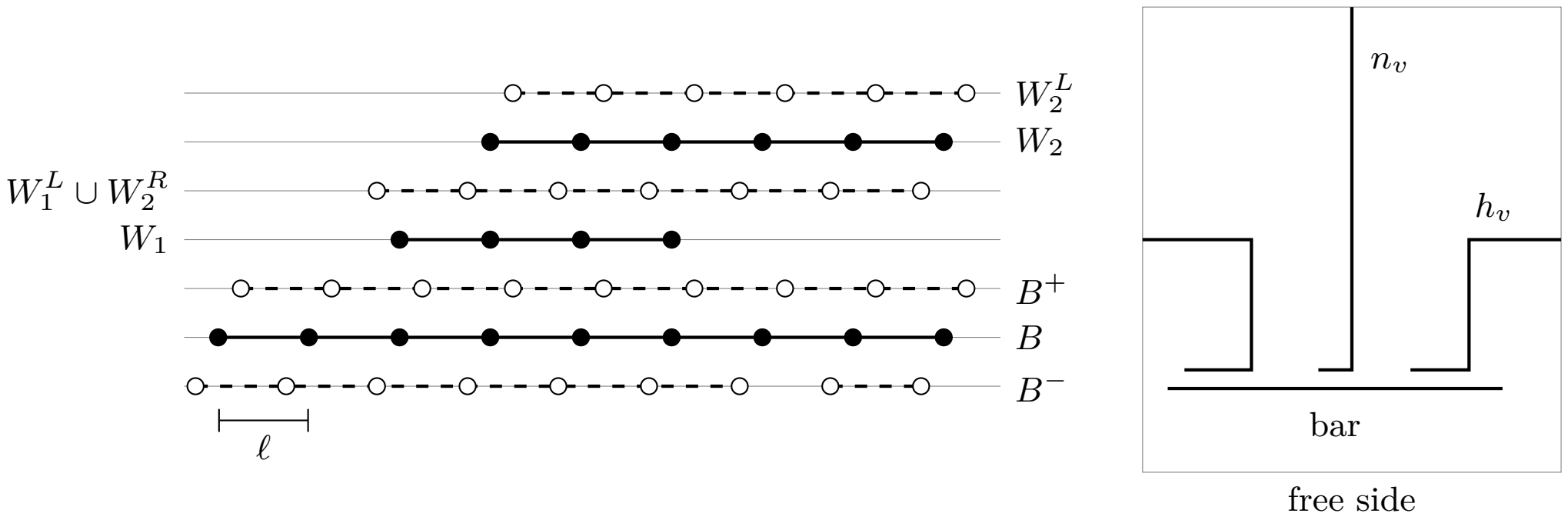

Theorem~\ref{thm:noptas} needs a growing $L/s$; already at constant $L/s$ there is no FPTAS.
\begin{theorem}\label{thm:npbounded}
Let $C_V,C_E>0$ be rational and $M=\max\{2,\lceil C_V/(\sqrt2C_E)\rceil\}$.
Deciding $\GGD(G,H)\le\tau$ is $\mathcal{NP}$-hard for plane graphs $G,H$ in $\R^2$ that are both disjoint unions of paths, with integer coordinates of polynomial size, all edges of the same length, and $L/s=M$.
More precisely, from a planar graph $\Gamma$ of maximum degree $3$ one computes in polynomial time such $G,H$, a rational number $\upsilon>0$ and an explicit expression for a real number $K_0$ with
\begin{equation}\label{eq:npbounded}
\GGD(G,H)=K_0+\upsilon\,\bigl(|V(\Gamma)|-\alpha(\Gamma)\bigr),
\end{equation}
where $\alpha(\Gamma)$ is the independence number of $\Gamma$.
So for every $L/s\ge M$ the GGD has no FPTAS on $\G_{2,s,L}(\R^2)$ unless $\mathcal{P}=\mathcal{NP}$, as the gap in~\eqref{eq:npbounded} is a polynomial fraction of $\GGD$.
\end{theorem}
\begin{proof}[Proof idea of Theorem~\ref{thm:npbounded}]
We reduce from maximum independent set in planar graphs $\Gamma$ of maximum degree~$3$ \cite{GareyJohnson1977}; the gadgets (Figure~\ref{fig:hb-gadget}) and the no-FPTAS argument are in \appref{app:hb}.
A \emph{wire} is a path of $G$ with at least a constant number $N$ of vertices, at most one bend, edges of length $\ell=2M$ and vertices in $(2\mathbb{Z})^2$, and its two \emph{lines}, its translates by $\pm\lambda$ for a vector $\lambda\in\{\pm1\}^2$, belong to $H$, whose vertices lie in $(2\mathbb{Z}+1)^2$.
Every vertex of $G$ is at distance $\theta=\sqrt2$ from its two partners on the lines and at least $\theta'=\sqrt{10}$ from every other vertex of $H$, so a wire has two cheap states: matched onto one of its lines, with no edge cost, possibly leaving one end vertex unmatched.
The choice of $M$ makes the saving $C_V\theta$ of an unmatched vertex at most half the unit $\upsilon=2C_E\ell$, the price of an unmatched edge of each graph, so leaving vertices unmatched does not pay.
The accounting makes this exact.
Matching every edge of $G$, with every vertex at distance $\theta$ from its partner, would cost a constant $K_0$.
In units of $\upsilon$, a matching then pays, for each component $W$ of $G$, a potential $c(W)$ that adds $1$ for each unmatched edge of $W$, subtracts $\beta=C_V\theta/\upsilon\le\frac12$ for each unmatched vertex, and adds the displacement of its vertices beyond $\theta$; so $\Cost(\pi)=K_0+\upsilon\sum_Wc(W)$, with $c(W)\ge0$ (\appref{lem:hb-accounting}).
A wire with $c(W)<1$ lies on one of its lines, except possibly for one unmatched end vertex (\appref{lem:hb-rigid}).
A vertex of $\Gamma$ becomes a straight wire, its \emph{bar} $B$, whose line $B^-$ lacks one edge in $H$: only $B^+$ is free for a bar, and a bar on $B^-$ costs one unit.
An edge $AU$ of $\Gamma$ becomes a \emph{chain} of wires from a \emph{port} of $A$, whose right line lies inside $A^+$, to a port of $U$, and each wire \emph{relays} the previous one: the left line of the one shares three vertices with the right line of the next.
If the bar $A$ is on $A^+$, its port must take its left line, the shared vertices propagate this choice along the chain, and the last wire then needs its left line, in $U^+$.
So if $U$ is on $U^+$ too, that wire is on neither line and costs at least one unit.

Hence, from any matching, the vertices of $\Gamma$ whose bars are on their $+$ lines, minus one endpoint of every edge of $\Gamma$ between two of them, form an independent set of size at least $|V(\Gamma)|-\sum_Wc(W)$, as every other bar and the chain of every such edge cost at least one unit (\appref{lem:hb-lower}).
Conversely, for an independent set $I$, put the bars of $I$ on their $+$ lines and the others on their $-$ lines, and the chain of every edge $AU$ on its left lines if $A\in I$ and on its right lines otherwise; this gives $\sum_Wc(W)=|V(\Gamma)|-|I|$ (\appref{lem:hb-upper}).
Together these give~\eqref{eq:npbounded}.
The layout starts from a planar orthogonal drawing of $\Gamma$ in a polynomial grid \cite{BiedlKant1998,Valiant1981,TamassiaTollis1989}; the vertices of a wire all have the same residue modulo $\ell$, relays change it by the offsets $\lambda$ of the wires, so a chain reaches the port of its second bar only if its offsets add up to $0$ modulo $M$, and a stack of fewer than $2M$ straight trim wires achieves this, even around the cycles of $\Gamma$; and the vertices of each graph stay at least $2$ apart, so $L/s=\ell/2=M$.
\end{proof}

For $L/s$ below a multiple of $C_V/C_E$, however, the problem is easy.
\begin{proposition}\label{prop:mincut}
Let $G,H\in\Gc$ with $L/s<C_V/(4\Delta C_E)$.
Then $\GGD(G,H)$ and an optimal matching are computed in polynomial time, on a real RAM, by one minimum cut.
\end{proposition}
\begin{proofof}{Proposition~\ref{prop:mincut}}
By the hypothesis, $r=2\Delta C_EL/C_V<s/2$ in Lemma~\ref{lem:local}.
Call $(u,v)\in V^G\times V^H$ a \emph{candidate} if $|u-v|\le r$.
Two distinct vertices of $H$ are at least $s>2r$ apart, so they are not both candidates of one $u$, and likewise two distinct vertices of $G$ are not candidates of one $v$.
So the candidates form a matching of the bipartite graph on $V^G\sqcup V^H$; let $U\subseteq V^G$ be the set of vertices with a candidate, and $\mu\colon U\to V^H$ the injective map sending each to its candidate.
For $S\subseteq U$ let $\pi_S$ agree with $\mu$ on $S$ and send all other vertices to $\epsilon_V$; it is a matching since $\mu$ is injective.
By Lemma~\ref{lem:local} every optimal matching is some $\pi_S$, so $\GGD(G,H)=\min_{S\subseteq U}\Cost(\pi_S)$.

Call $e=(u,y)\in E^G$ \emph{paired} if $u,y\in U$ and $f_e\eqdef(\mu(u),\mu(y))\in E^H$; the map $e\mapsto f_e$ is injective as $\mu$ is.
Under $\pi_S$ an edge $e$ of $G$ is matched if and only if it is paired and both $u$ and $y$ lie in $S$, and then its image is $f_e$; an edge of $H$ is matched if and only if it is such an $f_e$.
A matched $e$ contributes $C_E\bigl||e|-|f_e|\bigr|$, while the same two edges contribute $C_E|e|+C_E|f_e|$ when they are not matched.
Therefore, with $a_u=C_V|u-\mu(u)|\ge0$ and $w_e=C_E(|e|+|f_e|-||e|-|f_e||)=2C_E\min\{|e|,|f_e|\}>0$,
\[
\Cost(\pi_S)=C_E\vol(G)+C_E\vol(H)+\Psi(S),\qquad \Psi(S)=\sum_{u\in S}a_u-\sum_{\substack{e=(u,y)\ \text{paired}\\u,y\in S}}w_e.
\]
To minimize $\Psi$, which is submodular, an instance of the selection problem \cite{Picard1976}, build a network with a source $\mathsf{s}$, a sink $\mathsf{t}$, a node for each $u\in U$ and a node for each paired $e$, with arcs $\mathsf{s}\to e$ of capacity $w_e$, arcs $e\to u$ and $e\to y$ of infinite capacity for $e=(u,y)$, and arcs $u\to\mathsf{t}$ of capacity $a_u$.
A cut of finite capacity whose source side contains the set $S$ of nodes of $U$ and a set $E'$ of paired edges has every edge of $E'$ with both endpoints in $S$, and its capacity is $\sum_{e\notin E'}w_e+\sum_{u\in S}a_u$.
For fixed $S$ this is smallest when $E'$ is the set of all paired edges with both endpoints in $S$, and then it equals $\sum_ew_e+\Psi(S)$.
So a minimum cut gives a minimizer of $\Psi$.
A strongly polynomial maximum flow algorithm uses only additions and comparisons of capacities.
\end{proofof}

\subsection{The reduction for bounded \texorpdfstring{$L/s$}{L/s}}\label{app:hb}
\subsubsection{Parameters and gadgets}\label{sec:hb-gadgets}
In this subsection $M,N,K_0,\theta,\theta',\ell,\beta,\beta',\upsilon$ have the following meanings only; Figure~\ref{fig:hb-gadget} shows the gadgets.
Fix $C_V,C_E$ and $M$ as in Theorem~\ref{thm:npbounded}, and put
\begin{gather*}
\ell=2M,\quad \theta=\sqrt2,\quad \theta'=\sqrt{10},\quad \upsilon=2C_E\ell,\\
\beta=\frac{C_V\theta}{\upsilon},\quad \beta'=\frac{C_V(\theta'-\theta)}{\upsilon}=(\sqrt5-1)\beta,\quad N=\max\Bigl\{4,\Bigl\lceil\frac{2}{\beta'}\Bigr\rceil\Bigr\}.
\end{gather*}
Then $\beta=C_V/(2\sqrt2MC_E)\le\frac12$ by the choice of $M$, hence $\beta'<1$ and $N-1\ge1/\beta'$.
For a unit axis vector $d$ write $d^\perp$ for $d$ rotated by $+90^\circ$; if $d$ is a heading, $d^\perp$ points to its left.

A \emph{wire} is a directed path $W$ of at least $N$ vertices, with vertices in $(2\mathbb{Z})^2$ and axis-parallel edges of length $\ell$, that is straight or has exactly one bend.
Its \emph{offset} is a vector $\lambda=\lambda(W)\in\{\pm1\}^2$ with $\lambda\cdot d^\perp=1$ for the heading $d$ of each of its arms.
If $W$ has headings $d_1,d_2$, this forces $\lambda=d_2-d_1$ at a left turn and $\lambda=d_1-d_2$ at a right turn.
If $W$ is straight with heading $d$, then $\lambda=d^\perp+\varsigma d$ with $\varsigma\in\{\pm1\}$ free.
The \emph{lines} of $W$ are its translates $W^L=W+\lambda$ and $W^R=W-\lambda$, and the \emph{partners} of $x\in W$ are $x\pm\lambda$.
Reversing the direction of a wire replaces $\lambda$ by $-\lambda$ and exchanges the names $W^L,W^R$.

\emph{Relay rule.}
A wire $Y$ \emph{relays} a wire $X$ if the last arm of $X$ and the first arm of $Y$ have at least two edges and the same heading $d$, and the first vertex of $Y$ is the third-to-last vertex of $X$ plus $\lambda(X)+\lambda(Y)$.
Then the last three vertices of $X^L$ are the first three vertices of $Y^R$, and $Y$ runs parallel to $X$ at lateral distance $(\lambda(X)+\lambda(Y))\cdot d^\perp=2$ on its left, while its shift along $d$ is $0$ or $\pm2$.

\emph{Bar.}
A \emph{bar} is a straight wire $B$ with vertices $b_i$, heading $h$ and offset $\lambda_B=h^\perp+h$, with lines $B^+=B+\lambda_B$ and $B^-=B-\lambda_B$.
In $H$ the line $B^-$ lacks one edge, called the \emph{removed edge}, which is not incident to an end vertex of $B^-$.

\emph{Port.}
A \emph{port} of a bar $B$ is a straight wire $W$ with heading $h$, vertices $b_i+2h^\perp$ for a block of consecutive indices $i$ avoiding the two ends of $B$, and offset $h^\perp-h$.
Then $W^R=W-\lambda(W)$ is contained in $B^+$, and in fact the partner $x-\lambda(W)$ of $x=b_i+2h^\perp$ is $b_i+\lambda_B$.

\emph{Chain.}
For an edge $AU$ of $\Gamma$, oriented arbitrarily, its \emph{chain} is a sequence of wires $W_1,\dots,W_m$ in which $W_1$ is a port of the bar $A$, each $W_{i+1}$ relays $W_i$, and the reversal of $W_m$ is a port of the bar $U$.
Thus $W_m$ has heading $-h_U$ and $W_m^L\subset U^+$.

\emph{Instance.}
$G$ is the union of all bars and chain wires, one for each vertex and each edge of $\Gamma$, and $H$ is the union of all their lines, with coinciding vertices and edges identified, minus the removed edges.
The following lemma is proved in \cref{sec:hb-layout}.

\begin{lemma}[layout]\label{lem:hb-layout}
From a planar graph $\Gamma$ of maximum degree $3$, in polynomial time, one can compute $G,H$ as above with integer coordinates of polynomial size such that:
\begin{enumerate}
\item\label{it:plane} $G,H$ are plane, all their edges have length $\ell$, $V^G\subset(2\mathbb{Z})^2$ and $V^H\subset(2\mathbb{Z}+1)^2$, the vertices of $G$ are pairwise at least $2$ apart, with equality attained, and those of $H$ are pairwise at least $2$ apart; so $L/s=M$;
\item\label{it:paths} every component of $H$ is a path, namely a line $B^+$, one of the two pieces of a line $B^-$, or a union $X^L\cup Y^R$ for $Y$ relaying $X$, and the components of $G$ are the bars and wires;
\item\label{it:sep} the two lines of a wire lie in different components of $H$, and the two pieces of $B^-$ too;
\item\label{it:dist} every vertex of $G$ is at distance exactly $\theta$ from its two partners and at distance at least $\theta'$ from every other vertex of $H$;
\item\label{it:overlaps} two lines of different wires share a vertex only if they are $X^L,Y^R$ for $Y$ relaying $X$, sharing exactly three vertices, or $W_1^R$ and $A^+$, or $W_m^L$ and $U^+$, for the chain of an edge $AU$, in which case the line of the chain wire lies in the bar's line and avoids its end vertices; in particular a line $B^-$ shares no vertex with any other line.
\end{enumerate}
\end{lemma}

\subsubsection{Accounting and the two bounds}\label{sec:hb-outline}
Let $\pi$ be a matching.
For a component $W$ of $G$, let $k_W$ be the number of unmatched edges of $W$, and $j_W$ the number of unmatched vertices of $W$, and put
\[
c(W)=k_W-\beta j_W+\frac{C_V}{\upsilon}\sum_{\substack{x\in W\\ \pi(x)\ne\epsilon_V}}\bigl(|x-\pi(x)|-\theta\bigr).
\]
\begin{lemma}[accounting]\label{lem:hb-accounting}
With $K_0=C_E\ell(|E^H|-|E^G|)+C_V\theta|V^G|$, we have $\Cost(\pi)=K_0+\upsilon\sum_Wc(W)$ for every matching $\pi$.
Moreover $c(W)\ge0$.
\end{lemma}
\begin{proof}
We also show the following, used below. $(\ast)$ If $c(W)<1$, then either all vertices and edges of $W$ are matched, or exactly one vertex and one edge are unmatched, the vertex being an end vertex of $W$ and then $\sum_x(|x-\pi(x)|-\theta)<\theta\,$; in both cases the matched vertices form a subpath $P$ with $|P|\ge|W|-1$ whose edges are all matched.
All edges have length $\ell$, so a matched edge costs $0$, and $\pi$ is a bijection from the matched edges of $G$ to the matched edges of $H$, as it is injective on vertices.
If $m$ is their number, then $\Cost(\pi)=C_V\sum_x|x-\pi(x)|+C_E\ell(|E^G|-m)+C_E\ell(|E^H|-m)$.
Subtracting $K_0$ gives $2C_E\ell(|E^G|-m)+C_V\sum_x(|x-\pi(x)|-\theta)-C_V\theta\,\#\{\text{unmatched vertices}\}$, which is $\upsilon\sum_Wc(W)$.
By Lemma~\ref{lem:hb-layout}(\ref{it:dist}) the terms $|x-\pi(x)|-\theta$ are nonnegative.
Consider $W$ with $n=|W|\ge N\ge4$ vertices, and write $k=k_W$, $j=j_W$.
If $j=n$ then $k=n-1$, and $c(W)=n-1-\beta n\ge n/2-1\ge1$.
If $j<n$ then each maximal run of unmatched vertices has at least as many incident edges as vertices, and all of them are unmatched, so $k\ge j$ and $c(W)\ge k(1-\beta)\ge k/2$.
So $c(W)\ge0$ in all cases, and $c(W)<1$ forces $j<n$ and $k\le1$.
If $k=0$ then $j=0$.
If $k=1$ then $j\le1$, and $j=0$ would give $c(W)\ge1$; so $j=1$, and a vertex with only one unmatched incident edge is an end vertex.
Then $c(W)=1-\beta+\frac{C_V}{\upsilon}\sum_x(|x-\pi(x)|-\theta)<1$ is the stated bound, since $\beta=C_V\theta/\upsilon$.
\end{proof}

\begin{lemma}[rigidity]\label{lem:hb-rigid}
If $c(W)<1$ for a chain wire $W$, then there is a line $\Lambda$ of $W$ such that every vertex of $W$ is matched to its partner on $\Lambda$, except possibly one end vertex of $W$, which is unmatched.
If $c(B)<1$ for a bar $B$, the same holds with $\Lambda=B^+$.
\end{lemma}
\begin{proof}
Let $P$ be as in $(\ast)$, with vertices $x_1,\dots,x_q$ in the order of $W$.
Consecutive vertices go to adjacent vertices of $H$ and $\pi$ is injective, so the image of $P$ is a path in a component $C$ of $H$, and by Lemma~\ref{lem:hb-layout}(\ref{it:paths}) $C$ is a path, traversed monotonically by $\pi$.
A matched vertex that does not go to a partner is at distance at least $\theta'$ from its image by Lemma~\ref{lem:hb-layout}(\ref{it:dist}), and so contributes at least $\beta'$ to $c(W)$.
We show that all vertices of $P$ go to partners.

If $k_W=1$, $(\ast)$ bounds the total excess of the distances over $\theta$ by less than $\theta$, and $\theta=\sqrt2<\sqrt{10}-\sqrt2=\theta'-\theta$, so there is no non-partner.
If $k_W=0$, then $P=W$, and there are fewer than $1/\beta'\le N-1\le|W|-1$ non-partners, so at least two vertices $x_a,x_b$ with $a<b$ go to partners.
By Lemma~\ref{lem:hb-layout}(\ref{it:sep}) both partners lie on one line $\Lambda$ of $W$, and if $\Lambda$ is $B^-$, on one of its two pieces, because they lie in the same component $C$.
Then $\Lambda[a..b]$ is a subpath of the path $C$, with $b-a$ edges, joining $\pi(x_a)$ and $\pi(x_b)$.
The image of $x_a,\dots,x_b$ is the subpath of $C$ with the same endpoints, so $\pi(x_i)=\Lambda[i]$ for $a\le i\le b$.
Extend to $i>b$ by induction: $\pi(x_{i+1})$ is a neighbour in $C$ of $\Lambda[i]$ different from $\Lambda[i-1]$, and as $C$ is a path there is at most one such neighbour.
If the edge $\Lambda[i]\Lambda[i+1]$ is in $H$, that neighbour is $\Lambda[i+1]$, as required.
Otherwise $\Lambda[i]\Lambda[i+1]$ is a removed edge, and $\Lambda[i]$ has no other neighbour, because $B^-$ shares no vertex with other lines by Lemma~\ref{lem:hb-layout}(\ref{it:overlaps}), contradicting that $x_ix_{i+1}$ is matched.
The extension to $i<a$ is symmetric.

So in both cases all of $P$ goes to partners, and these lie on one line $\Lambda$, again by Lemma~\ref{lem:hb-layout}(\ref{it:sep}), since the image of $P$ lies in one component of $H$.
For a chain wire this is the claim.
For a bar, suppose $\Lambda=B^-$.
Let $b_gb_{g+1}$ be the edge of $B$ whose translate was removed.
It is not incident to an end vertex of $B$, and $P$ misses at most one end vertex, so $P$ contains $b_g$ and $b_{g+1}$, and the edge $b_gb_{g+1}$ is matched since all edges of $P$ are.
Its image is the removed edge, which is not an edge of $H$, a contradiction.
\end{proof}
Both hypotheses are needed: a removed edge incident to an end vertex of $B^-$ would cost the bar only $1-\beta$, and a port with fewer than $1/\beta'$ vertices could relocate to the part of $B^-$ below it, at distance $\theta'$ with every edge matched, for a total below $1$.

\begin{lemma}[lower bound]\label{lem:hb-lower}
For every matching $\pi$, one can compute in polynomial time an independent set of $\Gamma$ of size at least $|V(\Gamma)|-\sum_Wc(W)$.
In particular $\sum_Wc(W)\ge|V(\Gamma)|-\alpha(\Gamma)$.
\end{lemma}
\begin{proof}
Say that a bar or chain wire $W$ is \emph{on} a line $\Lambda$ of $W$ if every vertex of $W$ is matched to its partner on $\Lambda$, except possibly one end vertex, which is unmatched.
Then the image of $W$ contains all of $\Lambda$ except at most one end vertex of $\Lambda$; we say that $W$ \emph{occupies} these vertices.
By Lemma~\ref{lem:hb-rigid}, a bar that is not on $B^+$ has $c\ge1$, and a chain wire that is on neither of its lines has $c\ge1$.
Let $I^*$ be the set of vertices of $\Gamma$ whose bars are on $B^+$.

Let $AU$ be an edge of $\Gamma$ with $A,U\in I^*$, and suppose that each wire of its chain $W_1,\dots,W_m$ is on one of its lines.
By Lemma~\ref{lem:hb-layout}(\ref{it:overlaps}), $W_1^R\subset A^+$ avoids the end vertices of $A^+$, so all its vertices are occupied by $A$.
Hence $W_1$ is not on $W_1^R$, since $\pi$ is injective and $W_1$ has a matched vertex, so it is on $W_1^L$.
Suppose $W_i$ is on $W_i^L$.
Let $s_1,s_2,s_3$ be the three vertices shared by $W_i^L$ and $W_{i+1}^R$, in order.
The vertex $s_2$ is an end vertex of neither line, so $W_i$ occupies it, and $W_{i+1}$ would occupy it too if it were on $W_{i+1}^R$; so $W_{i+1}$ is on $W_{i+1}^L$.
Inductively $W_m$ is on $W_m^L\subset U^+$, whose vertices are all occupied by $U$, a contradiction.
Therefore every edge of $\Gamma$ inside $I^*$ has a wire in its chain with $c\ge1$, and every vertex outside $I^*$ has a bar with $c\ge1$.
These are distinct components of $G$, and all other terms are nonnegative by Lemma~\ref{lem:hb-accounting}, so $\sum_Wc(W)\ge|V(\Gamma)|-|I^*|+e(I^*)$, with $e(I^*)$ the number of edges inside $I^*$.
Deleting one endpoint of each such edge leaves an independent set of size at least $|I^*|-e(I^*)$.
\end{proof}

\begin{lemma}[upper bound]\label{lem:hb-upper}
For every independent set $I$ of $\Gamma$ there is a matching with $\sum_Wc(W)=|V(\Gamma)|-|I|$.
\end{lemma}
\begin{proof}
Send every vertex of $B$ to its partner on $B^+$ if $B\in I$, and on $B^-$ otherwise.
For an edge $AU$ with its orientation, send all vertices of $W_1,\dots,W_m$ to their partners on the lines $W_i^R$ if $A\notin I$, and on the lines $W_i^L$ if $A\in I$; in the latter case $U\notin I$.
This is injective by Lemma~\ref{lem:hb-layout}(\ref{it:overlaps}): the lines used by one chain are not of the form $X^L,Y^R$ together; $W_1^R$ is used only if $A$ is on $A^-$; $W_m^L$ is used only if $U$ is on $U^-$; and the port lines ($W_1^R$ or $W_m^L$) of different chains at one bar are disjoint.
All distances are $\theta$, so the sum in $c(W)$ vanishes and all vertices are matched.
Each edge of a wire goes to an edge of a line, which is an edge of $H$ unless it is a removed edge, and that happens for exactly one edge of each bar outside $I$.
So $c(B)=1$ for these bars and $c(W)=0$ for all other components.
\end{proof}

Together with Lemma~\ref{lem:hb-accounting} these give~\eqref{eq:npbounded}.

\begin{proof}[Proof of Theorem~\ref{thm:npbounded}]
Identity~\eqref{eq:npbounded} follows from Lemmas~\ref{lem:hb-accounting}, \ref{lem:hb-lower} and~\ref{lem:hb-upper}, taking a maximum independent set in Lemma~\ref{lem:hb-upper}, with Lemma~\ref{lem:hb-layout} for the instance.
Vertex cover is $\mathcal{NP}$-complete on planar graphs of maximum degree $3$ \cite[Lemma~1]{GareyJohnson1977}, and complements of vertex covers are independent sets, so computing $\alpha(\Gamma)$ on these graphs is $\mathcal{NP}$-hard.
By~\eqref{eq:npbounded}, $\alpha(\Gamma)\ge a$ if and only if $\GGD(G,H)\le\tau_a\eqdef K_0+\upsilon(|V(\Gamma)|-a)$.
The number $K_0$ is irrational in general, so we replace $\tau_a$ by a rational in the gap.
Since $\GGD(G,H)$ lies in $K_0+\upsilon\mathbb{Z}$, it is at most $\tau_a$ if and only if it is at most $\tau$, for any $\tau\in[\tau_a,\tau_a+\upsilon)$.
Let $\bar\theta$ be a rational with $\sqrt2\le\bar\theta\le\sqrt2+\upsilon/(2C_V|V^G|)$, of polynomially many bits, and take $\tau=C_E\ell(|E^H|-|E^G|)+C_V\bar\theta|V^G|+\upsilon(|V(\Gamma)|-a)$, which is rational and lies in $[\tau_a,\tau_a+\upsilon/2]$.

For the second statement, let $\mathcal{A}$ be an FPTAS on $\G_{2,s,L}(\R^2)$ with $L/s\ge M$.
Scaling the plane by $s/2$ multiplies all costs by $s/2$ and moves our instances into this class, which requires only that vertices are at least $s$ apart and edges at most $L$ long.
Let $\delta=\upsilon/(2K_0+2\upsilon|V(\Gamma)|)$, irrational in general as $K_0$ is; the numbers $K_0/\upsilon$ and $|V(\Gamma)|$, and so $1/\delta$, are polynomial in the size of $\Gamma$, and we run $\mathcal{A}$ with ratio $1+\delta'$ for a rational $\delta'\in[\delta/2,\delta]$ of polynomially many bits.
By~\eqref{eq:npbounded}, the returned matching $\pi$ has $\Cost(\pi)\le\GGD(G,H)+\delta'(K_0+\upsilon|V(\Gamma)|)\le\GGD(G,H)+\upsilon/2$, that is, $\sum_Wc(W)\le|V(\Gamma)|-\alpha(\Gamma)+\frac12$.
Lemma~\ref{lem:hb-lower} turns $\pi$ into an independent set of size at least $\alpha(\Gamma)-\frac12$, hence of size $\alpha(\Gamma)$.
If the scheme returns only a value, the same gap of $\upsilon/2$ decides whether $\alpha(\Gamma)\ge a$, with $K_0$ computed to polynomially many bits.
\end{proof}

\begin{remark}
We do not claim membership in $\mathcal{NP}$, as costs are sums of square roots.
The gap in~\eqref{eq:npbounded} is one unit $\upsilon$ in a value of order $\upsilon|V^G|$, so there is no conflict with Theorem~\ref{thm:B}, and no $\mathcal{APX}$-hardness at constant $L/s$ follows.
The construction needs $M\ge2$: for $\ell=2$ the neighbouring index of a line aliases to the other diagonal of a vertex, so some non-partner lies at distance $\theta$ and item~(\ref{it:dist}) of Lemma~\ref{lem:hb-layout} fails.
\end{remark}

\subsubsection{The layout: proof of Lemma~\ref{lem:hb-layout}}\label{sec:hb-layout}
A vector $\mu\perp\lambda$ has $\mu\cdot d\neq0$ of one sign on all arms: $\mu=d_1+d_2$ at a bend, and $\mu=d-\varsigma d^\perp$ on a straight wire.
So $x\mapsto x\cdot\mu$ is strictly increasing along $W$, and therefore $W$, $W^L$ and $W^R$ are pairwise disjoint simple polygonal paths.
Reversing a chain yields a chain with the same wires, since the reversal of $X$ relays the reversal of $Y$ if $Y$ relays $X$; the two ends of a chain differ only by the trim stack, which sits at the end of $A$, and the bounds below hold at both.

\emph{Trim stack.}
A \emph{trim stack} of size $k$ at a port $W_1$ of $A$ consists of straight wires $W_2,\dots,W_{k+1}$ of exactly $N$ vertices each, with heading $h_A$ and offsets $\lambda(W_{r+1})=h_A^\perp+\varsigma_rh_A$.
It changes $\sum_i\lambda(W_i)$ by $k\,h_A^\perp+(\sum_r\varsigma_r)h_A$.

\emph{The drawing.}
We start from an orthogonal drawing of $\Gamma$: its vertices are at distinct points of $\mathbb{Z}^2$, and its edges are simple paths along grid lines between them, meeting only at common endpoints and containing no other vertex.
For a planar graph of maximum degree $3$ on $n$ vertices such a drawing with polynomially many grid points exists and is computed in polynomial time \cite{Valiant1981,TamassiaTollis1989}; see also \cite{BiedlKant1998}.
Disconnected graphs are handled by drawing the components disjointly.
At $p_v$, the grid point of $v$, at most three of the four directions are used, so we choose a \emph{free} direction $f_v$ among the unused.

\emph{Constants.}
The following constants count edges of length $\ell$:
\[
a=2M(N-3)+6,\quad w=a+8,\quad \gamma=2N+12,\quad R=w+a+6+\gamma,\quad\Pi=4R.
\]
A grid point $g$ is placed at $\Phi(g)=\Pi\ell g\in(\ell\mathbb{Z})^2$, and its \emph{tile} is the closed square of radius $2R\ell$ about $\Phi(g)$.
Tiles have disjoint interiors.

\emph{Frames.}
For a vertex $v$, let $n_v=-f_v$ and let $h_v$ be such that $h_v^\perp=n_v$.
We write $(x,y)_v=\Phi(p_v)+xh_v+yn_v$ for local coordinates, a rotation of the plane by a multiple of $90^\circ$ about a point of $(\ell\mathbb{Z})^2$.
Rotation preserves left and right and the lattices $(2\mathbb{Z})^2$ and $(2\mathbb{Z}+1)^2$, so wires, offsets and relays have the same form in local coordinates.

\emph{Bars.}
Let $\xi,\zeta\in\{0,-2\}$ be given by $(\xi+1)h_v+(\zeta+1)n_v=(1,1)$, and let $y_v=\zeta-\gamma\ell$.
The bar of $v$ has vertices $b_i=(\xi+i\ell,y_v)_v$ for $-w-a-4\le i\le w$, heading $h_v$ and offset $\lambda_B=h_v+n_v$.
Its removed edge is the translate by $-\lambda_B$ of $b_0b_1$.
So $b_i+\lambda_B\in(1,1)+(\ell\mathbb{Z})^2$ for every bar: all lines $B^+$ lie on one lattice of period $\ell$.

\emph{Slots.}
An edge $e$ at $v$ leaves $p_v$ in a direction $d\neq f_v$.
It uses \emph{slot} $j=1,2,3$ of $v$ according to $d=-h_v,n_v,h_v$, with \emph{column} $x_j=(j-2)w\ell$ and first index $i_j=(j-2)w-a-2$.
The port of $e$ at $v$ is $b_{i_j+r}+2n_v$, $r=0,\dots,N-1$; the block avoids the ends of $B$, since $a\ge N-1$.

\emph{Nominal route.}
Orient the edge $e=AU$ arbitrarily, with drawn path $g_0=p_A,\dots,g_r=p_U$, using slots $j,j'$.
The \emph{nominal corners} of $e$ are, in order: $(x_j,y_A)_A$; then $(x_j,0)_A$ if $j\neq2$; the points $\Phi(g_s)$ at which the path bends; then $(x_{j'},0)_U$ if $j'\neq2$; and $(x_{j'},y_U)_U$.
Consecutive corners lie on a common axis-parallel line, because $(x_j,0)_A$ and $\Phi(p_A)$ lie on the grid line of the exit when $j\ne2$, and $x_2=0$.
Prepending the heading $h_A$ and appending $-h_U$, and deleting a corner between two equal headings, we obtain corners $q_1,\dots,q_p$ with $p\ge2$ and headings $d_0=h_A,d_1,\dots,d_p=-h_U$, each perpendicular to the next.

\emph{Offsets and trim.}
The chain will consist of the port $W_1$ of $A$, a trim stack, wires $X_1,\dots,X_p$ where $X_j$ has its bend near $q_j$ with headings $d_{j-1},d_j$, and the reversed port $W_m$ of $U$.
The offsets of $W_1$, $W_m$ and all $X_j$ are forced; let $\lambda_\Sigma$ be their sum.
Every offset has both coordinates odd, so the coordinates of $\lambda_\Sigma$ have the same parity.
Let $r_n=-\lambda_\Sigma\cdot n_A$ and $r_h=-\lambda_\Sigma\cdot h_A$; we choose a stack of size $k\in[M,2M-1]$ with $k\equiv r_n\pmod M$ and sum of signs $S\equiv r_h\pmod M$.
Such $S\in\{-k,-k+2,\dots,k\}$ exists: if $M$ is odd then these $k+1>M$ values, in steps of the invertible $2$, cover all residues; if $M$ is even then $S$ has the parity of $k$, and this is the parity of $r_n$, and so of $r_h$, and the values cover all residues of that parity.
Hence
\begin{equation}\label{eq:closure}
\sum_i\lambda(W_i)\equiv(0,0)\pmod M.
\end{equation}

\emph{Residues.}
All vertices of a wire have the same residue modulo $\ell$, in both coordinates, since each step changes one coordinate by $\ell$.
Write $\mathrm{res}(W)$ for it.
The relay rule gives $\mathrm{res}(Y)=\mathrm{res}(X)+\lambda(X)+\lambda(Y)$.
Let $W_1,\dots,W_m$ be the chain, with $W_{m-1}=X_p$.
The port of $A$ has $\mathrm{res}(W_1)=(1,1)+\lambda(W_1)$, as $W_1^R$ lies on the common lattice, and summing the relays,
\[
\mathrm{res}(X_p)=(1,1)+2\sum_{i<m-1}\lambda(W_i)+\lambda(X_p).
\]
The reversed port of $U$ has $\mathrm{res}(W_m)=(1,1)-\lambda(W_m)$, as $W_m^L$ lies on the common lattice, and if $W_m$ is to relay $X_p$, then $X_p$ must have the residue $(1,1)-2\lambda(W_m)-\lambda(X_p)$.
The difference of the two residues is $2\sum_i\lambda(W_i)$, which is $0$ modulo $\ell=2M$ by~\eqref{eq:closure}.
So a chain with~\eqref{eq:closure} lands on the lattice of $U$.

\emph{Port and stack, in the frame of $A$.}
Let $W_1$ be the port, with first vertex $(x^0,y_A+2)_A$, $x^0=\xi+i_j\ell$, and let $W_{r+1}$, $r=1,\dots,k$, be the stack wires, of $N$ vertices each, each relaying the previous one, $W_{r+1}$ in row $y_A+2+2r$.
Their local offsets are $(\varsigma_r,1)$, and $W_1$ has $\varsigma_0=-1$.
The first vertex of $X_1$ is the third-to-last vertex of $W_{k+1}$ plus $\lambda(W_{k+1})+\lambda(X_1)$, where $\lambda(X_1)$ has the local form $(-1,1)$.
This vertex $s_1$ is in row $y_A+2k+4\le y_A+2\ell+2$, and has abscissa $x^0+(k+1)(N-3)\ell+\sum_{r<k}(\varsigma_r+\varsigma_{r+1})+\varsigma_k-1=x^0+(k+1)(N-3)\ell-2+2S$.
Since $k\le2M-1$ we have $|{-2}+2S|\le2+2k\le2\ell$ and $(k+1)(N-3)\le2M(N-3)$, so the abscissa is at most $x^0+(a-4)\ell$.
As $x^0\le x_j-(a+2)\ell$, the vertex $s_1$ is at abscissa at most $x_j-6\ell$.

\emph{Landing, in the frame of $U$.}
Let $Z$ be the port of $U$, with local vertices $z_r=b_{i_{j'}+r}+2n_U$.
Traversed outward from the bar, the reversal of $X_p$ relays $Z$, with outward offsets $(-1,1)$ for both in the local frame, so its first vertex is $s^*=z_{N-3}+(-2,2)$, in row $y_U+4$.
Let $c^*$ be the first point of $\{s^*+t\ell h_U:t\in\mathbb{N}\}$ with abscissa at least $x_{j'}-\ell$, so its abscissa is in $[x_{j'}-\ell,x_{j'})$.
As $a-N+5\ge3N-1$, there are at least $5$ steps from $s^*$ to $c^*$.
This $c^*$ is the prescribed bend of $X_p$.

\emph{Corners and integer landing.}
We define the bends $c_1,\dots,c_p$ of $X_1,\dots,X_p$ in this order, with $\delta_j=\lambda(X_j)+\lambda(X_{j+1})$.
The bend $c_1$ is $s_1$ plus an integer number of steps $\ell d_0$.
For $j\ge2$ the bend $c_j$ is $c_{j-1}+\delta_{j-1}$ plus an integer number of steps $\ell d_{j-1}$.
So the integer sets the coordinate of $c_j$ along $d_{j-1}$, within its residue, and leaves the perpendicular coordinate fixed.
The rule is as follows.
For $j\le p-2$, the coordinate of $c_j$ along $d_{j-1}$ is taken within $\ell/2=M$ of that of $q_j$.
For $j=p-1$, it is taken equal to that of $c^*-\delta_{p-1}$.
For $j=p$, it is taken equal to that of $c^*$.
The last two choices are possible by the computation of residues, as $X_{p-1}$ and $X_p$ then have the residues required.
The coordinate of $c_p$ along $d_{p-1}$ is the chosen one, and its coordinate along $d_{p-2}\perp d_{p-1}$ was fixed at $c_{p-1}$, so $c_p=c^*$.
If $p=2$ the first of these two choices is made on the arm $d_0$ at $c_1$.

\emph{Drift stays in the tube.}
Let $e_j=c_j-q_j$.
For $2\le j\le p-2$ we have $|e_j\cdot d_{j-1}|\le M$ by the rule, and $e_j\cdot d_j=\pm e_{j-1}\cdot d_{j-2}+\delta_{j-1}\cdot d_j$, since $q_{j-1},q_j$ differ only along $d_{j-1}$ and $d_j=\pm d_{j-2}$; so $|e_j\cdot d_j|\le M+2$.
At the ends, $e_p$ is less than $\ell$ along $h_U$ and $4$ along $n_U$, and $|e_{p-1}\cdot d_{p-2}|\le\ell+2$, and $e_1\cdot n_A\in[\ell+4,2\ell+2]$, as $k\ge M$.
Write $D=\ell+2$.
Then every point of a chain that is not on the first or the last arm is within sup-distance $D$ of the nominal segment of its arm, or lies between the rows $y+4$ and $y+2\ell+2$ of the bar at the start of a stub.
The first arm of $X_1$ has at least $5$ steps, since $c_1$ has abscissa at least $x_j-\ell-2$ and $s_1$ at most $x_j-6\ell$.
Each arm $d_j$, $1\le j\le p-1$, has
\[
q\ge\gamma-5=2N+7
\]
steps, in $c_{j+1}=c_j+\delta_j+q\ell d_j$.
Indeed, the shortest nominal arms are the stubs of slots $1$ and $3$, of length $\gamma\ell-\zeta\ge\gamma\ell$, and the deviations at their ends and $\delta_j$ add up to at most $(2\ell+2)+(\ell+2)+2\le5\ell$; all other nominal arms have length at least $(\Pi-2w)\ell$.

\emph{Wires.}
The wire $X_j$ continues from $c_j$ for $x=\lceil(q+2)/2\rceil$ steps along $d_j$, and $X_{j+1}$ begins at $c_j+\delta_j+(x-2)\ell d_j$ and reaches $c_{j+1}$ in $y=q+2-x$ steps.
So $X_{j+1}$ relays $X_j$, with $x,y\ge N+4$.
Thus $|X_j|\ge N$ for all $j$, and the three shared vertices are at least $2$ steps from each of the two bends.
The wire $X_1$ starts at $s_1$, and $X_p$ ends at $s^*$ along $d_p$, where $W_m$, the reversal of $Z$, relays it.
Every wire has at most one bend and an offset of the required form.

\emph{Related wires.}
Call two wires \emph{related} if one relays the other, or one is a bar and the other a port of it.
Let $d_\infty$ denote the distance in the sup norm between polygonal paths.
\begin{claim}\label{cl:clearance}
If $W,W'$ are not related then $d_\infty(W,W')\ge4$.
If they are related, then each has a straight arm, parallel to the other at lateral distance exactly $2$, while the rest of each is at sup-distance at least $4$ from the other wire.
\end{claim}
\begin{proof}
\emph{Related wires.}
A port is straight, and lies in the row of its bar shifted by $2n_v$.
For a relay, the relay rule gives parallel arms at lateral distance $2$.
The bend of each wire is at least $2$ steps from the shared vertices, so at distance at least $2\ell-2\ge6$ along the arm from the end of the other wire, and the rest of the wire lies beyond it.

\emph{Tiles.}
Let the \emph{box} of a vertex $v$ be the sup-ball of radius $(R-1)\ell$ about $\Phi(p_v)$; the bar reaches $(w+a+4)\ell+2$ along $h_v$ and $\gamma\ell+2$ along $-n_v$, and the wires of the slots up to their corners on row $0$ lie in it too.
Outside the boxes, by the drift bound, every wire lies within $D$ of a segment of a grid line used by the drawing.
So a point of a wire in a tile at sup-distance less than $4$ from the boundary of the tile is within $D+4$ of the midpoint of a side of the tile, and it lies on the arm of the chain whose drawn path uses the grid segment through that midpoint.
Each grid segment is used by at most one edge of $\Gamma$, and an arm outside the boxes holds parts of only two wires, $X_j$ and $X_{j+1}$, which are related.
Hence two points of unrelated wires at sup-distance less than $4$ lie in one tile, and the same argument shows that two points of a chain at sup-distance less than $4$ in different tiles lie on one arm.

\emph{Different chains and bars, in one tile.}
A tile whose grid point is not a vertex meets at most one chain, as the drawing is non-crossing, and this chain passes once.
In the tile of $v$, the bar is in row $y_v$, its ports are related to it, and all other wires are in rows at least $y_v+4$.
All wires of slot $j$ have abscissa at most $x_j+D$ except on the exit of slot $3$; all wires of slot $j$ other than the exit of slot $1$ have abscissa at least $x^0_j=\xi+i_j\ell\ge x_j-(a+2)\ell-2$.
Since $x^0_{j+1}\ge x_j+(w-a-2)\ell-2=x_j+6\ell-2$, the wires of different slots are in disjoint ranges of abscissae, at least $5\ell-4\ge4$ apart; the exits of slots $1$ and $3$ extend these ranges outward, away from the others.

\emph{One chain.}
Let $W_i,W_{i'}$ be wires of one chain with $i'\ge i+2$.
If both are on the first arm, they are stack wires, the port or $X_1$, in rows at distance at least $4$.
Otherwise each has a part on arms $d_j,d_{j'}$ respectively, with $j\neq j'$.
If $|j-j'|\ge2$, these arms are far apart: a tile of a non-vertex meets at most two arms, which are consecutive; a tile of a vertex meets at most the port arm, the stub and an exit of a chain, and the port arm and the exit are at least $(\gamma-4)\ell$ apart; and in different tiles the statement on tiles applies, since a drawn path is simple and so does not return to a tile.
If $j'=j+1$, the arms meet at the bend of $X_{j+1}$, and the wires end at least $y-2$ steps before it and start at least $x-2$ steps after it, or are in the stack, so they are more than $4$ apart.
\end{proof}

\emph{Proof of the statements.}
(\ref{it:plane}) The parity statement holds by construction, since the vertices of wires are even and offsets are odd.
Distinct points of the lattices are at least $2$ apart, and the port is at distance exactly $2$ from its bar.
By Claim~\ref{cl:clearance}, distinct wires are disjoint, and a wire is simple by monotonicity, so $G$ is plane.
For $H$, each line is simple, the two lines of one wire are disjoint, and lines of unrelated wires are at sup-distance at least $4-1-1=2$.
For related wires $X,Y$ with the parallel arms at lateral $0$ and $2$, on the parallel arms the lines lie in the rows $-1,1$ and $1,3$; other parts of lines are at sup-distance at least $2$ from all lines of the other wire.
So the only intersection is in row $1$, between $X^L$ and $Y^R$.
These have the same residue along the row by the relay rule, and by the relay rule they overlap in exactly the three shared vertices and two shared edges for a relay, as $X^L$ ends at $s_3$ and $Y^R$ starts at $s_1$.
For a bar and port, $W^R$ is a block of $B^+$, and the edges coincide.
Hence the segments of $H$ meet at most in common endpoints, and all edges have length $\ell$.

(\ref{it:overlaps}) This is the previous paragraph, with $a\ge N-1$ for the ends of $B$.

(\ref{it:paths}) By~(\ref{it:overlaps}) the unions listed are pairwise disjoint.
Each is a path: $B^+$ and the pieces of $B^-$ directly, and $X^L\cup Y^R$ because it is the union of two simple paths meeting in a common subpath at the end of the first and at the start of the second.
Pieces of $B^-$ have at least two vertices since the removed edge is not incident to an end, so $H$ has no isolated vertices, and $G,H\in\G_0(\R^2)$.
Every line of a chain wire is in exactly one union: $W_1^R\subset A^+$, $W_m^L\subset U^+$, and the others are $W_i^L\cup W_{i+1}^R$.

(\ref{it:sep}) For a bar, $B^+$ and the pieces of $B^-$ are different unions.
For a chain wire $W_i$, the lines lie in the unions indexed by the relays $(i-1,i)$ and $(i,i+1)$, or in $A^+$ and in the first relay union when $i=1$, or the last relay union and $U^+$ when $i=m$; and $m\ge2$.

(\ref{it:dist}) Let $x$ be a vertex of a wire $W$ and $v\in V^H$.
By parity $x-v$ has odd coordinates, so $|x-v|\ge \theta$, with equality if and only if $v-x\in\{\pm1\}^2$, and $|x-v|\ge \theta'$ otherwise.
The vertices $x\pm\lambda(W)$ are in $H$ and at distance $\theta$.
Suppose that $v=x+\kappa$ with $\kappa\in\{\pm1\}^2$ and $\kappa\neq\pm\lambda(W)$, and let $v=x'\pm\lambda(W')$ with $x'\in W'$.
Then $x'-x\in\{0,\pm2\}^2$.
If $W'=W$ then $x'=x$, since distinct vertices of $W$ differ by at least $\ell\ge4$ in a coordinate, and $v$ is a partner, a contradiction.
Otherwise $d_\infty(W,W')\le2$, so by Claim~\ref{cl:clearance} the wires are related and $x,x'$ lie on the parallel arms, in rows $0$ and $\pm2$ of a common frame along the heading $d$.
The vertex $v$ is at row distance $1$ from both $x$ and $x'$, so it is in the row between them, which is the row shared by a line of $W$ and a line of $W'$.
A partner of $x$ lies in that row too, and that row has a single residue modulo $\ell$ along $d$, by the relay rule, or for a port by $W^R\subset B^+$.
This partner and $v$ have coordinates along $d$ in $\{x\cdot d\pm1\}$ and congruent modulo $\ell\ge4$, so they coincide, a contradiction.

\emph{Size.}
The drawing has $O(n)$ grid lines, and for fixed $C_V,C_E$ all of $M,N,a,w,\gamma,R,\Pi$ are constants, so $G$ and $H$ have $O(n^2)$ vertices and integer coordinates of absolute value $O(n)$.
Any fixed integer $N\ge\max\{4,2/\beta'\}$ will do, so all computations are on integers.
This completes the proof of Lemma~\ref{lem:hb-layout}.
\qed

\section{Experiments}\label{sec:exp}
\begin{figure}[H]
\centering
\includegraphics[width=\linewidth]{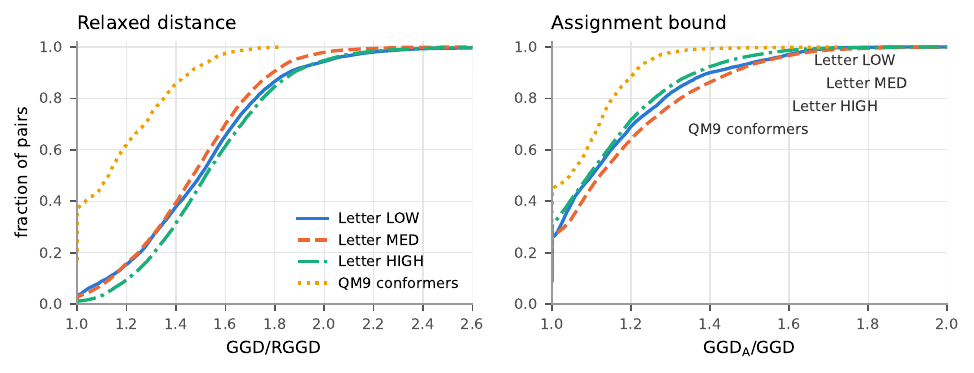}
\caption{Empirical distributions of the ratios $\GGD/\RGGD$ (left) and $\GGDA/\GGD$ (right), with $C_V=C_E=1$, over all pairs of a test drawing and a prototype for the three distortion levels of \textsc{Letter} ($11{,}250$ pairs each) and over $2{,}500$ pairs of aligned conformers of QM9 molecules.
Medians: $1.50$, $1.47$, $1.52$ and $1.13$ for the lower bound; $1.10$, $1.12$, $1.09$ and $1.05$ for the assignment bound.}
\label{fig:bracket}
\end{figure}

On $500$ QM9 molecules with $5$ conformers each and on the \textsc{Letter} drawings~\cite{Riesen2008}, with the exact GGD from an integer program (\appref{app:exp} and \appref{fig:bracket}; code at \codeurl), the median ratio $\GGD/\RGGD$ is $1.13$ on aligned QM9 conformers and $1.47$--$1.52$ on \textsc{Letter} ($1.50$--$1.64$ over all $1.7$ million pairs), far below the constant of Theorem~\ref{thm:A} ($91$ and about $10^4$).
By Lemma~\ref{lem:lb}, scanning in increasing $\RGGD$ until it reaches the best exact value found gives an exact nearest neighbour, as in filter-and-verify~\cite{Zheng2015}, here after a median of $1$ to $20$ exact distances per query against $750$ \textsc{Letter} drawings.
On the four datasets of~\cite{Chambers2026}, $\RGGDdelta$ is within $5$ points of the best of six published distances on each (\appref{tab:cccg}), ahead by $1.8$ points on the synthetic set and, with $C_V$ tuned on the evaluation, by one graph on the leaves.

\expheading{Data and computation}\label{app:exp}Our first dataset consists of $500$ molecules sampled from QM9, with their reference geometries (hydrogens included) as geometric graphs in $\R^3$, atoms as vertices and covalent bonds as edges; for each molecule we generated $5$ conformers with RDKit (ETKDG embedding followed by MMFF optimization), aligned to the reference on the known atom correspondence.
Our second dataset is the \textsc{Letter} collection of the IAM Graph Database \cite{Riesen2008}: distorted drawings of the $15$ capital letters that consist of straight lines only, at three levels of distortion (LOW, MED, HIGH), with $750$ training and $750$ test drawings per level and one prototype per letter; as in \cite{Majhi2023GMD}, crossing edges were preprocessed by inserting their intersection points as vertices.
The exact GGD was computed as a $0$--$1$ integer program (a binary variable for each pair of vertices and each pair of edges), which solves the aligned pairs of up to $30$ vertices quickly; pairs of different graphs take longer.
The \emph{assignment bound} $\GGDA$ is the cost of the matching returned by a linear assignment on the vertices with cost $C_V|u-v|+\frac12C_E\,\|\vec\ell(u)-\vec\ell(v)\|_1$, where $\vec\ell(\cdot)$ is the sorted vector of incident edge lengths, padded with zeros, and with the option of leaving a vertex unmatched at half the length of its star; any such matching is feasible for the GGD, so $\GGDA\ge\GGD$, and this is the bipartite bound of \cite{RiesenBunke2009} with geometric costs.

The class parameters of the molecules are $\Delta\le4$, $s\ge0.96$\,\AA\ and $L\le1.74$\,\AA, so $L/s\le1.82$, and the constant of Theorem~\ref{thm:A} with $C_V=C_E=1$ is $91$; on \textsc{Letter} it is about $10^4$.
Figure~\ref{fig:bracket} shows the distributions of the two ratios.

\expheading{The metric relaxation}
The metric $\RGGDdelta$ (with $\Delta=4$, and $\Delta=5$ on HIGH) never exceeded $\GGD$ on these pairs.
On \textsc{Letter}, over the $1.7$ million pairs of a test drawing and a training drawing or prototype, its median ratios $\GGD/\RGGDdelta$ are $1.56$, $1.66$ and $1.65$ on LOW, MED and HIGH, against $1.52$, $1.50$ and $1.64$ for $\RGGD$; on QM9 it is $2.28$, against $1.13$, because most atoms are hydrogens of degree $1$, whose displacement $\RGGDdelta$ divides by $\Delta$ where $\RGGD$ divides by the degree.
The triangle inequality, which $\RGGD$ need not satisfy (Example~\ref{ex:triangle}), failed on $0.06\%$ of the ordered triples of $90$ \textsc{Letter} graphs, by a factor of at most $1.13$.

\expheading{Correspondence and separation on molecules}
On the QM9 conformers, with $C_V=0.5$, the optimal matching leaves no atom unmatched for $95\%$ of the $2{,}500$ conformer pairs and recovers the true correspondence up to the symmetries of the molecule for $88\%$, and the assignment bound is exact for more than half of them.
Against a decoy, a different molecule with the same number of heavy atoms, the exact distance places all of a molecule's conformers closer to it than the decoy for $495$ of the $499$ molecules that have a decoy, and the metric relaxation $\RGGDdelta$, at $C_V=1$, for $491$.

\expheading{Certified nearest-neighbour search}
The scan sorts the database by $\RGGD$ to the query, starts with the assignment bound of the first item as the current best, and scans in order, computing $\GGD$ exactly and stopping as soon as $\RGGD$ reaches the best exact value found; by Lemma~\ref{lem:lb} every skipped item is no closer.
On \textsc{Letter}, with the training split as the database ($N_{\mathrm{db}}=750$) and $C_V=C_E=1$, it computed the exact distance for a median of $1$, $2$ and $20$ items per query on LOW, MED and HIGH (means $14$, $37$ and $126$), and the returned neighbour agreed with exhaustive search for all $2{,}250$ queries.

\expheading{Comparison with other distances}
Six distances were compared in~\cite{Chambers2026} on four datasets of small plane graphs by leave-one-out $k$-nearest-neighbour accuracy with the best $k\in\{1,3,5,7,9\}$; we use the data, labels and protocol of that study.

\begin{table}[H]\centering\footnotesize\setlength{\tabcolsep}{3.5pt}
\caption{Leave-one-out $k$-nearest-neighbour accuracy (\%) at the best $k$ on the datasets of \cite{Chambers2026} (GS: graph sampling, Tr: traversal distance, H: Hausdorff distance), for $C_V=C_E=1$ and, in parentheses, for the best $C_V\in\{\frac14,\frac12,1,2,4\}$; `Hausdorff (ours)' is our reimplementation of their method, and bold marks a value above the best of \cite{Chambers2026}.}\label{tab:cccg}
\begin{tabular}{@{}lcccccc@{}}
\toprule
 & best of \cite{Chambers2026} & Hausdorff (ours) & $\GGD$ & $\RGGD$ & $\RGGDdelta$ & $\GGDA$\\
\midrule
letters & $100.0$ (GS) & $99.8$ & $99.8$ ($100.0$) & $99.8$ ($100.0$) & $99.8$ ($99.8$) & $99.8$ ($100.0$)\\
leaves & $85.1$ (Tr) & $83.3$ & $84.2$ ($85.1$) & $80.7$ ($83.3$) & $82.5$ ($\mathbf{86.0}$) & $78.9$ ($79.8$)\\
characters & $94.8$ (H) & $94.8$ & $85.5$ ($88.1$) & $87.0$ ($87.4$) & $90.0$ ($90.0$) & $84.8$ ($88.7$)\\
synthetic & $81.5$ (Tr) & $80.7$ & $78.7$ ($78.7$) & $82.6$ ($83.1$) & $83.3$ ($\mathbf{84.0}$) & $75.9$ ($75.9$)\\
\bottomrule
\end{tabular}
\end{table}
In Table~\ref{tab:cccg}, $\RGGDdelta$ uses one $\Delta$ per dataset, the largest degree in it, and the synthetic row, where equal distances are frequent, is the best $k$ of the mean accuracy over $200$ random tie-breakings.
The metric $\RGGDdelta$ has the highest accuracy on the synthetic set by about $7$ of $399$ graphs, and with the weight chosen like $k$ also on the leaves, by one graph of $114$.
On the characters the Hausdorff distance is about $5$ points ahead of $\RGGDdelta$ even at its best weight.
The six distances of \cite{Chambers2026} are Hausdorff distances between sampled drawings, graph sampling \cite{Aguilar2024}, the Euler characteristic and persistent homology transforms, a labelled merge tree distance and the traversal distance.
The datasets are $450$ letter drawings of the IAM database in $15$ classes, $114$ outlines of Passiflora leaves with $11$ landmarks each in $7$ groups, $462$ Chinese characters in $66$ classes, and $399$ synthetic graphs in $19$ classes built to confound the Hausdorff distance.
Our sampled Hausdorff distance reproduces their accuracies on the first three datasets ($99.8$, $83.3$ and $94.8\%$, against their $99.78$, $83.33$ and $94.81\%$) and is within $1.5$ points on the fourth.
On these four datasets the median of $\GGD/\RGGD$ over all pairs is $1.50$, $1.33$, $1.65$ and $1.56$; the ratio exceeds $3$ on $0.06\%$ of the pairs of characters and $0.6\%$ of the synthetic pairs, with maxima $6.18$ and $7.75$, and on no pair of the other two.
The relaxations are cheap: on the synthetic set, all $79{,}401$ distances take $8$\,s for $\RGGDdelta$ and $90$\,s for $\RGGD$ on one core, in Python with a plain loop for $\RGGD$ and SciPy's assignment solver for $\RGGDdelta$, so that the asymptotically cheaper $\RGGD$ is slower here; \cite{Chambers2026} report, on a $12$-core machine, from $0.5$\,s for the Euler characteristic transform to $4$ hours for the merge tree distance, and $85$ minutes for the traversal distance, the most accurate of the six on two datasets.

\section{Discussion and open problems}\label{sec:open}
The main open question is whether the GGD admits a constant-factor approximation for unrestricted $L/s$: Theorem~\ref{thm:noptas} settles the $\mathcal{APX}$-hardness conjectured in~\cite{MajhiWenk2024}, but excludes only the factors $1+\gamma$, while our best factor is $O(L/s)$.
Two further gaps remain.
Theorem~\ref{thm:npbounded} and Proposition~\ref{prop:mincut} leave open the range $C_V/(4\Delta C_E)\le L/s<\max\{2,\lceil C_V/(\sqrt2C_E)\rceil\}$.
For fixed $d$, $\Delta$, $C_E/C_V$ and $\varepsilon$, the scheme of Theorem~\ref{thm:B} runs in polynomial time whenever $(L/s)^{2d-1}\log(2+L/s)$ is $O(\log n)$, while the reduction of Theorem~\ref{thm:noptas} needs $L/s$ polynomial in $n$; where between the two the transition lies is open.
The constant of Theorem~\ref{thm:A} is far from the observed ratios, below $3$ on over $99\%$ of the pairs (\appref{app:exp}).

\bibliography{refs}

\section*{AI Statement}
The problems, the relaxed distances, the constant-factor bracket, the approximation scheme and the $\mathcal{APX}$-hardness reduction were developed by the authors; an AI system (a large language model) was used to check these proofs and to polish the text.
For the $\mathcal{NP}$-hardness at bounded $L/s$ (Section~\ref{sec:hardbounded}; details in \appref{app:hb}), the AI system worked out the gadgets and the layout, and Proposition~\ref{prop:mincut} was also obtained with it; the authors drafted these proofs and checked them.
The AI system also wrote and ran the code for the experiments of Section~\ref{sec:exp} and for the test of \appref{sec:ptas-checks}.
The authors take full responsibility for the content.

\end{document}